\documentclass[pdflatex,sn-nature]{sn-jnl}
\pdfoutput=1
\usepackage{graphicx}
\usepackage{amsmath,amssymb,amsfonts}
\usepackage{booktabs}
\usepackage{siunitx}
\usepackage{xcolor}
\usepackage{adjustbox}
\usepackage{placeins}
\usepackage{hyperref}

\renewenvironment{table}[1][tbp]
  {\tableorg[#1]\centering\tablebodyfont}
  {\endtableorg}
\hypersetup{hypertexnames=false}
\setcitestyle{numbers,square,comma}
\unnumbered

\usepackage{array}
\usepackage{float}
\usepackage{textcomp}
\newcommand{\Eqref}[1]{Eq.~\eqref{#1}}

\newcommand{\SItext}{\section*{Supplementary Methods}}
\usepackage[T1]{fontenc}
\usepackage{newpxtext}
\usepackage{newpxmath}
\makeatletter
\def\Titlefont{\reset@font\fontsize{17bp}{21bp}\bfseries\selectfont\titraggedcenter}
\def\Authorfont{\reset@font\fontsize{10.5bp}{13bp}\selectfont\boldmath\titraggedcenter}
\def\addressfont{\reset@font\fontsize{9bp}{11bp}\selectfont\raggedcenter}
\let\arxiv@printabstract\printabstract
\def\printabstract{\vskip-34pt\hrule height0pt\relax\arxiv@printabstract}
\def\arxiv@corremail{}
\def\email#1{\gdef\arxiv@corremail{#1}}
\newcommand{\arxivcorrfootnote}{\begingroup\renewcommand\thefootnote{}%
\footnotetext{\hspace{-0.4em}$^{*}$Corresponding author: \href{mailto:\arxiv@corremail}{\arxiv@corremail}}\endgroup}
\makeatother

\begin{document}

\title{Emergent Traffic Waves as a Collective Risk Factor for Urban Freeway Crashes}

\author[1]{\fnm{Junyi} \sur{Ji}}
\author*[1]{\fnm{Derek} \sur{Gloudemans}}\email{derek.gloudemans@vanderbilt.edu}
\author[1]{\fnm{Gergely} \sur{Zach\'ar}}
\author[1]{\fnm{William} \sur{Barbour}}
\author[1]{\fnm{Jonathan} \sur{Sprinkle}}
\author[2]{\fnm{Benedetto} \sur{Piccoli}}
\author[1]{\fnm{Daniel B.} \sur{Work}}

\affil[1]{\orgdiv{Institute for Convergent Software Integrated Systems}, \orgname{Vanderbilt University}, \orgaddress{Nashville TN, 37212, United States}}
\affil[2]{\orgdiv{Department of Mathematical Sciences}, \orgname{Rutgers University - Camden}, \orgaddress{Camden NJ, 08102, United States}}

\abstract{Congestion is recurrent on urban freeways, yet its link to crashes has remained unresolved for decades because no instrument could accurately observe traffic waves and the crashes within them together. Here we address this question with a large-scale freeway testbed that tracks all individual vehicles along 4 miles of urban Interstate in Nashville. Across 470 days of morning peak traffic and 278 crashes, \textit{traffic waves}, stop-and-go disturbances that emerge from collective human driving, occupy only 24\% of the time--space area but account for 82\% of crashes. Slowdown and stoppage periods within traffic waves are associated with crash rates 50 and 40 times higher, respectively, than non-congested traffic, making waves a significant system-level risk factor. Waves travel upstream 1.34 miles and 7.2 minutes on average before a crash occurs, suggesting the potential for detection and response. These findings identify wave fronts as clear targets for safety-focused interventions including upstream driver warnings and wave-smoothing control.
}


\maketitle
\arxivcorrfootnote

\section*{Introduction}
In 2024, U.S. roads saw an estimated 6.18 million police-reported crashes, which killed 39,254 people and injured about 2.42 million~\cite{nhtsa2026overview}.
The negative impact does not end at the crash scene. Congestion caused by crashes, counted as travel delay, wasted fuel and added emissions, cost an estimated \$36 billion in 2019~\cite{blincoe2023economic}, and traffic incidents account for roughly a quarter of all congestion delay nationwide~\cite{margiotta2012analysis}.
Urban Interstates carry a large share of this burden. They claimed 3,095 lives in 2024~\cite{nhtsa2026fars}, and in Texas their crash rate per vehicle-mile traveled in 2025 was about three times that of rural Interstates~\cite{txdot2025rates}. For cities targeting \textit{Vision Zero}~\cite{johansson2009vision}, a goal to eliminate all major injury and fatality crashes while providing mobility, the urban freeway is therefore among the highest-impact places to intervene.

Much of what makes these roads risky is well understood. Contributing factors such as driver distraction~\cite{dingus2016driver} and weather and road conditions~\cite{theofilatos2014review} have been studied extensively, and countermeasures for them are well established. 
Far less attention has been paid to a phenomenon that commuters on congested urban freeways meet every day: traffic waves, which emerge from interactions among individual drivers and grow into stop-and-go congestion. 

\begin{figure}[t!]
\centering
\includegraphics[width=0.99\linewidth]{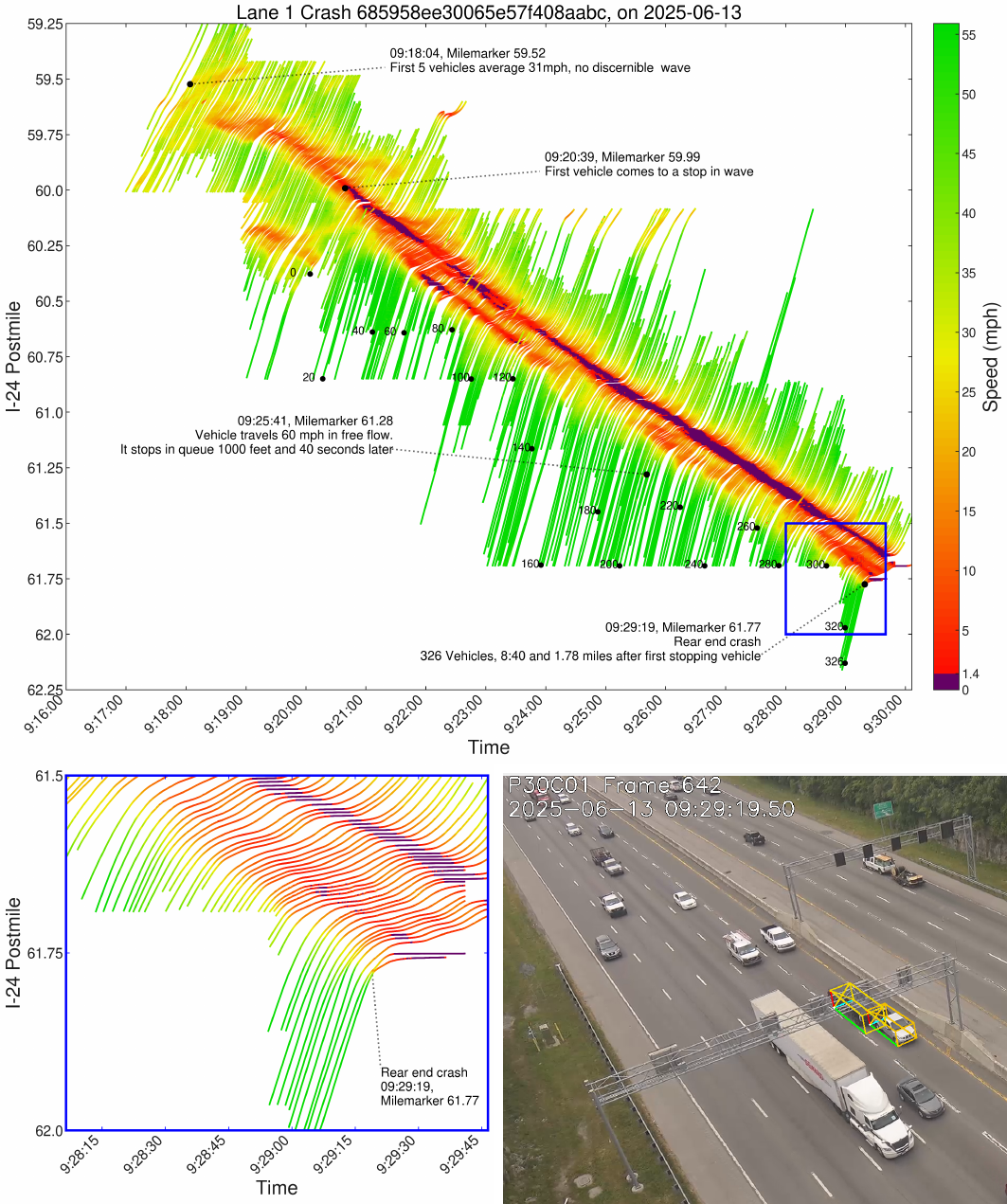}

\caption{(top) Vehicle positions versus time for a typical traffic wave containing a crash, from I-24 MOTION vehicle trajectory data for 2025-06-13. Trajectories are color-coded by instantaneous vehicle speed. The first recorded position of the first vehicle to come to a stop in the wave is denoted as vehicle 0, and every 20th vehicle afterwards is labeled. (bottom left) Closeup of vehicle trajectories including crash. (bottom right) Corresponding video frame containing rear-end crash.}
\label{fig:teaser}
\end{figure}

It is well known that crashes cause congestion. Whether the reverse also holds, that waves already moving through traffic are where crashes happen, has remained an open question. The question is more than half a century old. In 1968, William Vickrey, later a Nobel laureate in economics, conjectured and argued that crashes are an externality of congestion~\cite{vickrey1968automobile,vickrey1969congestion}, an idea that helped lay the economic foundation for congestion pricing. The five decades of empirical research that followed have not converged. Studies have variously concluded that congestion reduces crashes~\cite{shefer1997congestion}, has no significant effect~\cite{wang2009impact}, or increases them~\cite{chang2003relationship,golob2004freeway,zheng2010impact,yeo2013impact}, and the relationship between real-time traffic conditions and crash occurrence remains unresolved~\cite{roshandel2015impact}. This disagreement stems in part from a problem of observation: conventional traffic data obscure both the waves and the crashes.

\begin{figure}[t!]
    \centering
    \includegraphics[width=0.99\linewidth]{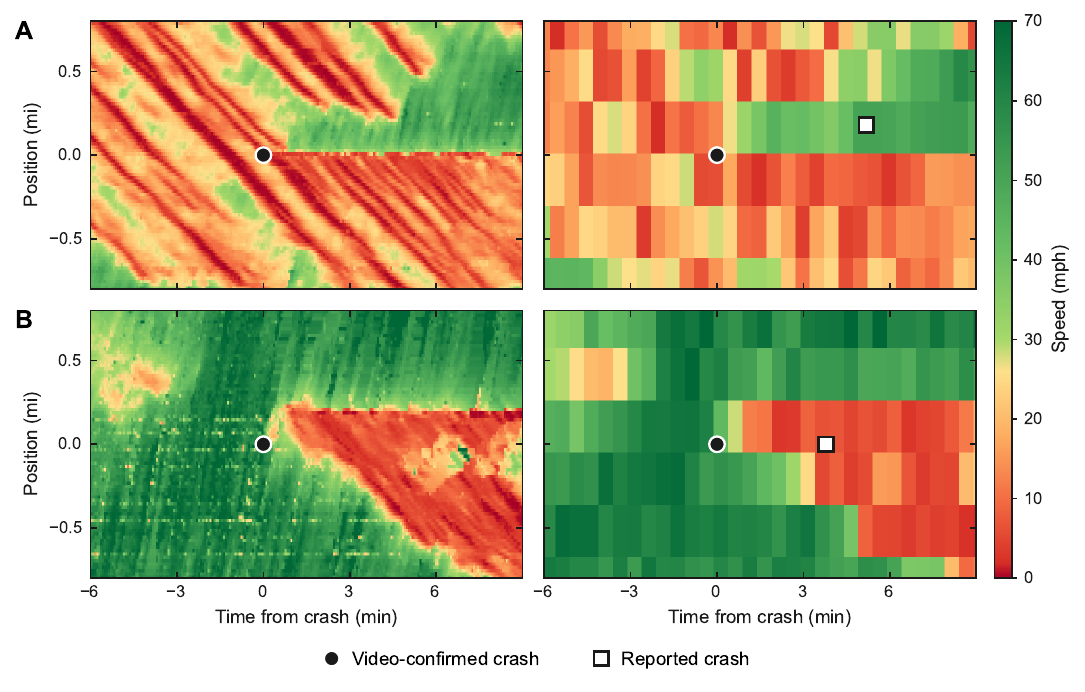}
    \caption{Resolution mismatch among wave-level traffic dynamics, vehicle-level crashes, conventional sensors and current crash-reporting practice. Two example crashes on I-24 as they happened (left) high-resolution traffic state fields, with video-verified crash times and locations; (right) emulated conventional sensor data with 500m and 30s reporting spatiotemporal resolution, and official DOT-reported crash time and location shown. (top) Example A:, crash occurs inside wave congestion, but is reported 5.2 min late and 0.18 mi downstream in non-congested traffic. (bottom) Example B: a crash occurs in non-congested traffic is reported 3.8 min late, by which time the congestion caused by the crash itself is present at the reported location.
    }
    \label{fig:mismatch}
\end{figure}

Two measurement problems stand in the way. First, conventional roadway sensors are too sparse in space and too coarse in time to resolve individual waves, so the sharp boundary between a wave and the traffic around it is averaged away~\cite{zheng2010impact,yeo2013impact}. Second, crash records are imprecise and incomplete. Reported crash times and locations carry errors large enough to place a crash in the wrong traffic state~\cite{zheng2010impact,yeo2013impact,coursey2024ft}, and not every crash appears in official reports.
\figurename~\ref{fig:mismatch} illustrates the consequence with two crashes on Interstate 24. Crash Example A occurs inside wave congestion but is reported in non-congested traffic by conventional sensor and reporting processes. Moreover, the wave boundary is not resolvable in the conventional sensor data. Crash Example B occurs in non-congested traffic but would be recorded as occurring in congestion (though this congestion is in reality caused by the crash itself). Errors of this kind can mask, or even reverse, the fundamental relationship between congestion and crashes.
Settling the question requires traffic observations wide enough in space and fine enough in time to follow entire waves, together with a crash record that is complete and precisely located. Existing sensor networks and reporting practices provide neither.

We addressed both problems with a sustained field campaign on I-24 MOTION~\cite{MOTION}, one of the world's largest freeway testbeds with 276 cameras covering 4 miles, on Interstate 24 near Nashville, Tennessee. Since June 1, 2024, our system have processed individual vehicle trajectories along 4 miles of freeway every day, a span long enough to capture traffic waves as they form, propagate and dissipate~\cite{wavetoolkit}. The same video identifies the time, location, vehicles and mechanism of each collision, independently of police reports. The campaign has produced more than 450,000 camera-hours of video, 1.4 petabytes in total, containing 278 manually confirmed crashes. To our knowledge, it is the largest comprehensive vehicle trajectory collection on an urban freeway to date. These data make it possible to follow a wave while resolving the behavior of every vehicle that passes through it. \figurename~\ref{fig:teaser} shows one example: a rear-end collision between two vehicles at the slowdown front of a wave that had already propagated through hundreds of vehicles. Drivers entering a slowdown front must respond to a reduction in the speed of traffic ahead, and a driver who fails to decelerate sufficiently can collide with the vehicle in front.

In this work, we analyze vehicle trajectories and video-confirmed collisions from 470 days of I-24 MOTION observations. The resulting dataset contains 278 crashes localized to one-second temporal and 0.01-mile spatial precision, allowing each collision to be placed within its corresponding traffic state and wave phase. The results of our analysis are clear and significant. Although traffic waves occupy only 24.0\% of the observed roadway time--space area, they contain 82.0\% of all crashes. Within traffic waves, crashes concentrate at slowdown fronts, where the estimated crash rate is 51.2 times that of non-congested traffic and 18.7 times that of wave speedup regions. Of the 187 crashes at slowdown fronts, 173 are rear-end collisions, consistent with failure to decelerate in response to the traffic ahead. For crashes occurring within waves, the associated wave had traveled upstream an average of 1.34 miles over 7.2 minutes before the collision.

The main contribution of this study is to provide the first direct evidence that crashes concentrate inside traffic waves. Traffic waves have long been treated as a nuisance that costs commuters time and fuel. Our findings establish them as a system-level risk factor for urban commuter traffic, alongside long-studied factors such as road geometry, weather and driver distraction~\cite{theofilatos2014review,dingus2016driver}. Meanwhile, traffic waves propagate with predictable dynamics, the risk can also be anticipated, which gives cities a new set of safety strategies for wave smoothing and then crash reductions.
More broadly, the work shows how observing an urban complex system at both the collective and the individual scale can link rare harmful events to the emergent patterns in which they concentrate.

\section*{Results}
To quantify the crash risk for each traffic state, we begin by examining crash rate, defined as the ratio of crash frequency to roadway time–-space exposure, across the identified traffic states. To this end, we apply the unified wave analysis (see \textit{Supplementary Information} Traffic State and Wave Analysis) to every crash event and every cell of the time--space diagram, which yields two key quantities. First, it assigns each crash to the traffic state prevailing at its time and location, and provides the exposure of each state, measured as the area that state occupies in the time--space diagram~\cite{mekker2020characterizing} and expressed in mile-hours. Second, it provides the wave travel distance and wave travel time associated with each crash, i.e., the distance and time the wave traveled upstream to the crash location from the first vehicle slowed by the wave; these quantities are used later to characterize the collective propagation pattern of waves. The crash rate for each state is then estimated by dividing the total number of crashes in that state by the total exposure of that state and scaling by 1000, as a crash rate per 1000 mile-hours.
\tablename~\ref{tab:wave-headline} summarizes the main results: the number and proportion of crashes in each traffic state, the share of each state in the time--space diagram, the corresponding crash rates, and qualitative crash mechanisms described by human annotators.
Results based on alternative exposure metrics, such as vehicle miles traveled (VMT) and vehicle hours traveled (VHT) are provided in the supporting information text.

\begin{table}
  \centering

  \caption{Crash events by traffic state across 470 study days. \textit{Crashes} gives the number and proportion of the 278 observed crashes assigned to each traffic state. \textit{Exposure} gives the roadway time--space occupied by each state, in mile-hours and as a proportion of the 8{,}444 roadway mile-hours observed. \textit{Crash rate} is the number of crashes per 1{,}000 roadway mile-hours. \textit{Relative rate} is the ratio of the crash rate in each state to that in non-congested traffic. \textit{Crash Mechanism} gives the number of crashes in each traffic state within each major collision category. Detailed category definitions are provided in \textit{Supplementary Information}, Table~\ref{S-tab:mechanism}.}
  \label{tab:wave-headline}

  \sisetup{table-number-alignment=center, uncertainty-mode=separate}
  \begin{adjustbox}{max width=\textwidth}
  \begin{tabular}{@{}lrr|rr|rr|ccccc}
    \toprule
    & \multicolumn{2}{c}{Crashes} & \multicolumn{2}{c}{\shortstack{Exposure}} & \multicolumn{2}{c}{Crash Rate} &  \multicolumn{5}{c}{Crash Mechanism} \\
    \cmidrule(lr){2-3} \cmidrule(lr){4-5} \cmidrule(lr){6-7} \cmidrule(lr){8-12}
    \rotatebox{0}{Traffic State} & \rotatebox{90}{Count} & \rotatebox{90}{Proportion (\%)} & \rotatebox{90}{Mile-Hours} & \rotatebox{90}{Proportion (\%)} & \rotatebox{90}{\parbox{4cm}{Per 1000 Mile-Hours}} & \rotatebox{90}{Relative Rate} & \rotatebox{90}{Rear-End} & \rotatebox{90}{Lane Change} & \rotatebox{90}{Rear-End + Lane Change} & \rotatebox{90}{Loss of Control} & \rotatebox{90}{Other} \\
    \bottomrule
    \bottomrule
    Wave Congestion &  228 & 82.0 &2025 &24.0  &112.6  &29.6   &                    203   & 4 & 14 & 3 & 4 \\ \midrule
    \hspace{3mm} a.) Wave Slowdown & 187 & 67.3   & 960& 11.37 & 194.8 &  51.2 &      173 & 3 & 8 & 3 & 0 \\
    \hspace{3mm} b.) Wave Stoppage & 32 & 11.5    &203 & 2.40 & 157.7 & 41.5  &    27 & 0 & 1 & 0 & 4  \\
    \hspace{3mm} c.) Wave Speedup & 9 & 3.2       &862 & 10.21 & 10.4 &  2.7 &     3 & 1  & 5 & 0 & 0  \\\midrule
    Non-Wave Congestion & 29 & 10.4   & 896 & 10.61 & 32.4 & 8.5 &    19 & 6 & 2 & 1 & 1 \\
    \midrule
     Non-Congested Traffic        & 21 & 7.6   & 5523 & 65.41  & 3.8 & 1.0 &   4 & 8 & 2 & 7 & 0 \\
    \bottomrule
    \bottomrule
    Total & 278 & 100.0            &8444 & 100.00 &  32.9 &    -- &          226 & 18 & 18 & 11  & 5\\
    \bottomrule
  \end{tabular}
  \end{adjustbox}
\end{table}

\subsection*{Most Crashes Occur in Traffic Waves} Of the 278 crashes observed during the study period, 228 (82.0\%) occur in \textit{wave congestion}. Of these, 187 occur during \textit{wave slowdown}, 32 during \textit{wave stoppage}, and 9 during \textit{wave speedup}; these categories account for 67.3\%, 11.5\%, and 3.2\% of all crashes, respectively. The remaining crashes are 29 (10.4\%) in \textit{non-wave congestion} and 21 (7.6\%) in \textit{non-congested traffic}.

\subsection*{Traffic Waves Occupy 24\% of the Observed Time--Space Area}
Exposure is measured in roadway mile-hours, where one mile-hour represents one mile of roadway observed for one hour. Traffic states are classified separately by lane, and exposure is then averaged across lanes. Across the 4.2-mile corridor and 470 study mornings, the dataset comprises 8{,}444 roadway mile-hours. Wave congestion accounts for 24.0\% of this exposure, non-wave congestion for 10.6\%, and non-congested traffic for 65.4\%. Within wave congestion, slowdown, stoppage, and speedup regions account for 11.4\%, 2.4\%, and 10.2\% of total exposure, respectively. Slowdown and speedup regions therefore have similar exposure.

\subsection*{Crash Rates Are Highest in Wave Slowdown and Stoppage Regions}
Wave slowdowns and stoppages have the highest crash rates of all traffic states, at 194.8 and 157.7 crashes per 1000 mile-hours, respectively—51.2 and 41.5 times the rate in non-congested traffic. Although slowdown and speedup regions account for similar proportions of the observed time--space domain, the crash rate in slowdown regions is 18.7 times that in speedup regions. Elevated crash rates within traffic waves are therefore concentrated in slowdown and stoppage regions. Additional analyses extending coverage to full 24-hour days, thereby including more non-congested traffic, and to roadway segments with fewer crashes show a consistent association between traffic waves and elevated crash rates (\textit{Supplementary Information}, Robustness Checks and Generalizability of the Findings).

\subsection*{Mechanisms for Crashes in Traffic Waves}
Crash mechanisms differ systematically across traffic wave states. We carefully review each crash video, which records the complete crash life-cycle (pre-crash, in-crash, and post-crash phases) and classify the crash into one of the mechanisms shown in \textit{Supplementary Information}, Table~\ref{S-tab:mechanism} (detailed descriptions for each crash are given in \textit{Supplementary Information}, Crash Annotation Methods). Crash mechanisms are grouped into five major categories as shown in \tablename~\ref{tab:wave-headline} revealing that each wave state contains a different dominant crash mechanism, consistent with the  maneuvers that traffic waves require drivers to perform.

In the wave slowdown state, most crashes are rear-end collisions (173 of 187), or occur because a failed lane change leads to a rear end. This is consistent with our understanding that the slowdown portion of a wave requires each successive vehicle to slow down to avoid colliding with the slowing vehicles in front of it. In the wave stoppage state, vehicles are exposed to repeated speed oscillations at very low speed, and crashes typically result from premature acceleration or late deceleration within these oscillations (rear end crashes). Interestingly, because stoppage regions often synchronize across lanes, there are few gaps for vehicles to change lanes into, so almost no lane change crashes occur in this state. By comparison, the wave speedup state shows a fundamentally different pattern; the majority of crashes (6 of 9) involve failed lane changes, as acceleration opens gaps in neighboring lanes that invite lane-change attempts. In non-congested traffic, most crashes are the result of either a failed lane change (8 of 21) or a single vehicle loss of control (7 of 21) due to weather or agressive driving.

\subsection*{Traffic Waves Precede Crashes by Miles and Minutes}

\begin{figure}[t]
    \centering
    \includegraphics[width=0.99\textwidth]{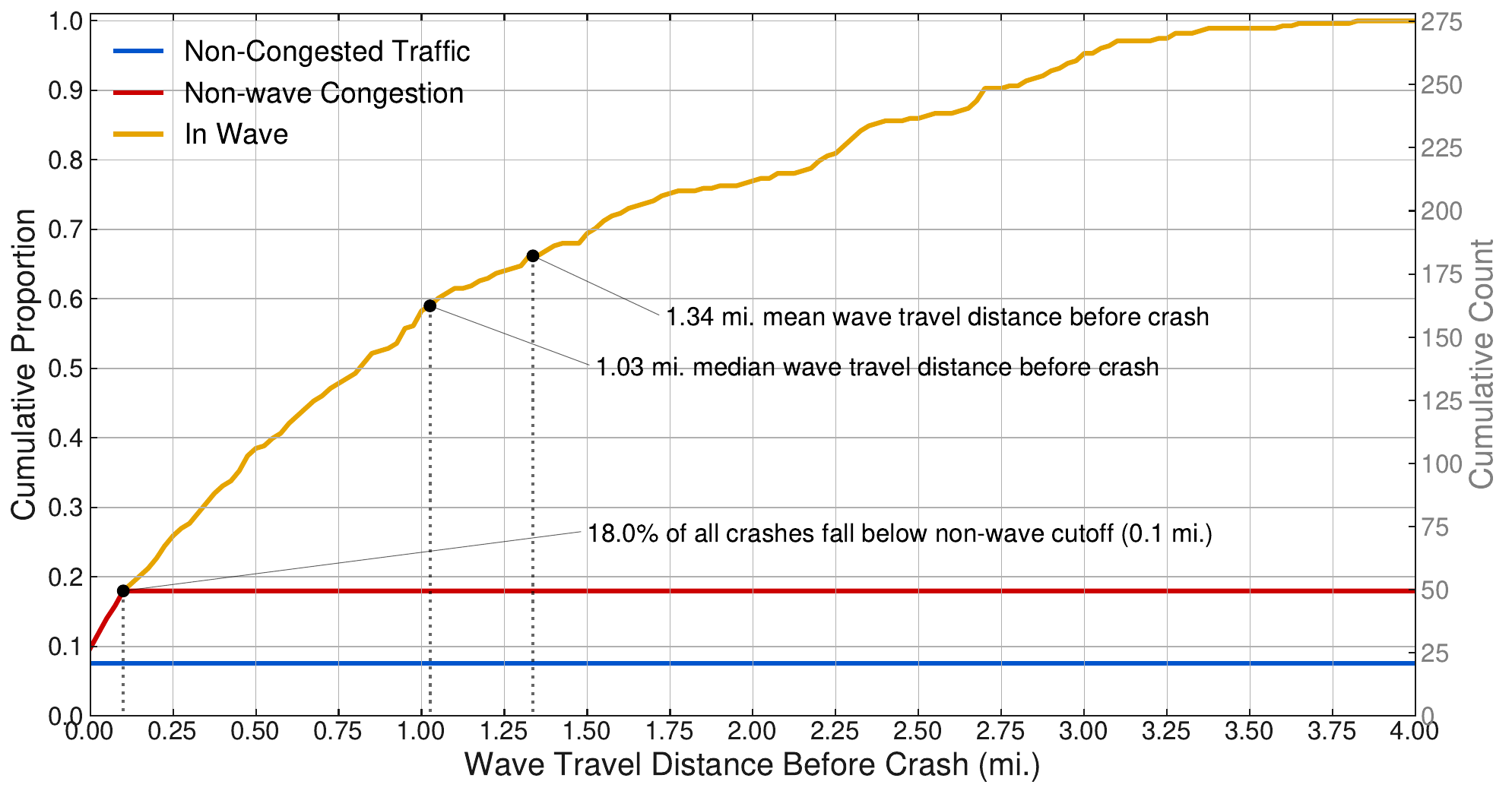}\hfill
    \\
    \includegraphics[width=0.99\textwidth]{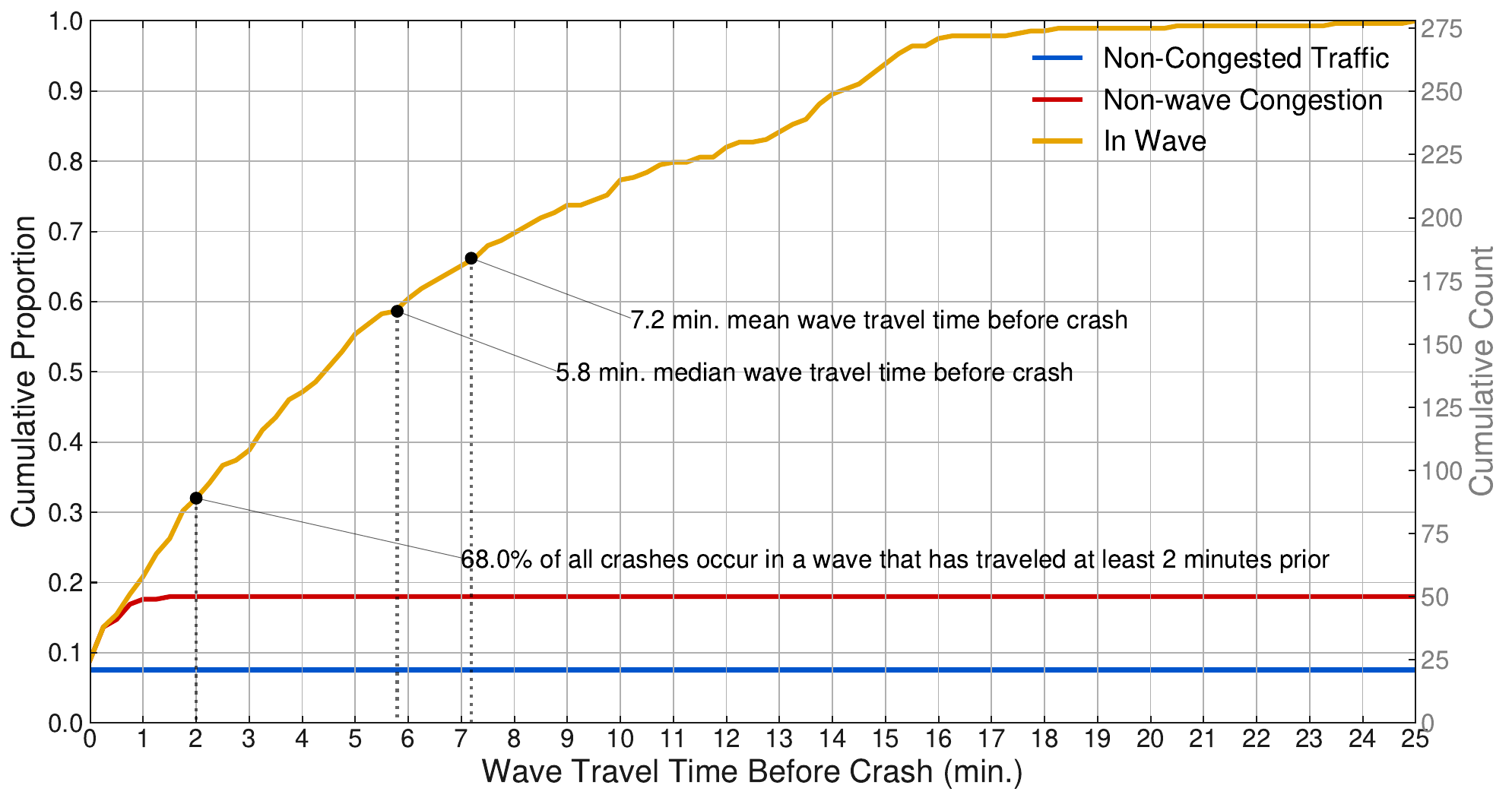}
    \caption{Cumulative density plots for wave travel distance (left) and time (right) before crash. Mean and median travel distances and times include only crashes in congestion (non-congested crashes where wave travel distance and time are zero are excluded). Note that the plot here presents a lower-bound estimate for the wave travel distance, as some waves might emerge outside the observation scope of the instrument.}
    \label{fig:wave-distance}
\end{figure}

For each crash in wave congestion, we trace the wave back to the first vehicle that slows, and we measure how far and for how long the wave propagates upstream before the crash occurs (Fig.~\ref{fig:wave-distance}). For all crashes in wave congestion, the mean wave travel distance prior to a crash is 1.34 miles (median 1.03 miles), and the mean wave travel time is 7.2 minutes. 68\% of all crashes occur within a wave that has already been traveling for at least 2 minutes, and for 10\% of crashes, the wave has traveled for at least 2.75 miles and 14 minutes. Crashes in non-congested traffic and non-wave congestion are plotted below the 0.1-mile wave threshold and are not included in the mean and median statistics.

\section*{Discussion}
We provide the first quantitative evidence that traffic waves are associated with freeway crash rates more than an order of magnitude higher than those in non-congested traffic, and that the majority of crashes in our study area occur within waves. The substantial differences between wave phases suggest that treating congestion as a single state can obscure where crash risk concentrates.

The contrast between slowdown and speedup regions is consistent with the different demands these phases place on drivers. At a slowdown front, each driver must decelerate in response to slowing traffic ahead. A delayed or insufficient braking response can close the gap to the preceding vehicle and result in a rear-end collision. During wave speedup, by contrast, a delayed acceleration response generally allows the preceding vehicle to pull farther away.

The waves associated with crashes propagate upstream for miles and minutes before collisions occur. This preceding history identifies a possible opportunity for intervention beyond the vehicles directly involved: preventing waves from forming or limiting their propagation could reduce crash occurrence. Existing traffic control strategies offer one set of approaches to test this possibility. Variable speed limits~\cite{lu2014review,marvelPaper}, ramp metering~\cite{papageorgiou2002freeway}, and infrastructure-based speed guidance~\cite{nakai2025mlgs} regulate traffic flow to prevent or mitigate the development of stop-and-go waves.

Even when waves cannot be prevented, tracking their propagation may provide advance warning to approaching drivers. Previous studies show that traffic waves travel upstream at relatively consistent speeds~\cite{schonhof2007empirical,wavetoolkit}; at the study site, the reported propagation speed is 12.01 $\pm$ 2.14 mph~\cite{ji2025stop}. Together with our observation that waves persist for miles and minutes before collisions occur, this suggests an opportunity to detect hazardous slowdown fronts before drivers encounter them. Roadside sensors or vehicle telematics could support wave tracking and warnings tailored to the anticipated time and location of a driver's encounter with a slowdown front.

Another set of approaches for mitigating the prevalence of traffic waves is by modifying the behavior of individual vehicles. Previous studies have demonstrated that connected and automated vehicles, or human drivers receiving guidance, can smooth the surrounding traffic flow even when they represent a small share of vehicles~\cite{ma2016freeway,stern2018dissipation,nice2021can,johansson2022platoon,lee2025traffic,coifman2026using}. These strategies have primarily been evaluated in terms of traffic efficiency and fuel consumption. Our findings motivate evaluating their safety benefits: suppressing traffic waves could reduce exposure to the slowdown fronts where crashes concentrate and reduce the magnitude of required deceleration for drivers passing through a wave behind a wave-smoothing vehicle.

Designing the next generation of roadway and vehicle technologies from a wave-aware standpoint could therefore yield large safety gains alongside the mobility benefits for which these technologies are already pursued. Approximately 6 million reported motor vehicle crashes occur annually in the United States~\cite{blincoe2023economic}, many within urban congestion, where it is believed that stop-and-go waves are widespread in congested urban traffic~\cite{treiber2010three,wilson2011inductance}. Even a modest reduction in crash risk at wave slowdown fronts could therefore yield substantial safety and economic benefits.

\section*{Conclusion}

This study discovers a new link between a phenomena (the traffic wave) that emerges from the collective actions of hundreds of drivers, and safety critical events (crashes) that occur on freeways. The crash rate near or within a wave front is more than an order of magnitude above that of non-congested traffic. Identifying this association required sustained observations that resolve both the evolving structure of traffic waves and the precise time and location of individual crashes, a combination not previously available at this scale.

The findings of this work identify a systemic factor in road safety: the collective traffic conditions surrounding individual crashes. Studies emphasizing driver error~\cite{singh2018critical,dingus2016driver} provide one perspective; our observations provide a complementary view, showing how the same slowdown front is sometimes negotiated safely by hundreds of vehicles before a collision occurs. Although this association does not establish causation, it identifies localized regions of elevated crash occurrence within a shared traffic pattern. Traffic-wave conditions should therefore be systematically monitored and considered in crash investigations and prevention alongside driver behavior, environmental conditions, roadway design and maintenance, and work zones.

More broadly, with respect to emergent phenomena in urban multi-agent systems, this paper makes the crucial finding that crashes are both the product of high-level system effects as well as individual driver error. A problem that was once viewed almost exclusively as the failing of individuals is here revealed to precipitate from a macroscale state for which no one individual is responsible, and, more importantly, for which there is a rich set of system level and individual level interventions becoming increasingly available to mitigate. Though traffic waves pose a danger, this danger has existed since before we understood it; understanding the link between traffic waves and crashes provides a new target for interventions much more salient than the goal of preventing all individual driver failures. 

\section*{Methods}

\subsection*{Traffic Observatory and Datasets}
We analyze westbound weekday-morning traffic recorded by I-24 MOTION on 470 days from June 1, 2024 through March 31, 2026. I-24 MOTION~\cite{MOTION} is a large-scale traffic observatory on Interstate 24 near Nashville, Tennessee, where 276 high-resolution cameras continuously capture the trajectories of every vehicle along an approximately 4.2-mile stretch of freeway. Each observation extends from 5:30 to 9:30 AM or 10:00 AM and covers the morning commute. Extensive traffic waves are observable on most days in the dataset (see \textit{Supplementary Information}, Fig.~\ref{S-fig:calendar}).  The resulting raw data contains more than 450,000 camera-hours of video and 278 crashes.

\begin{figure}[t!]
    \centering
    \includegraphics[width=\linewidth]{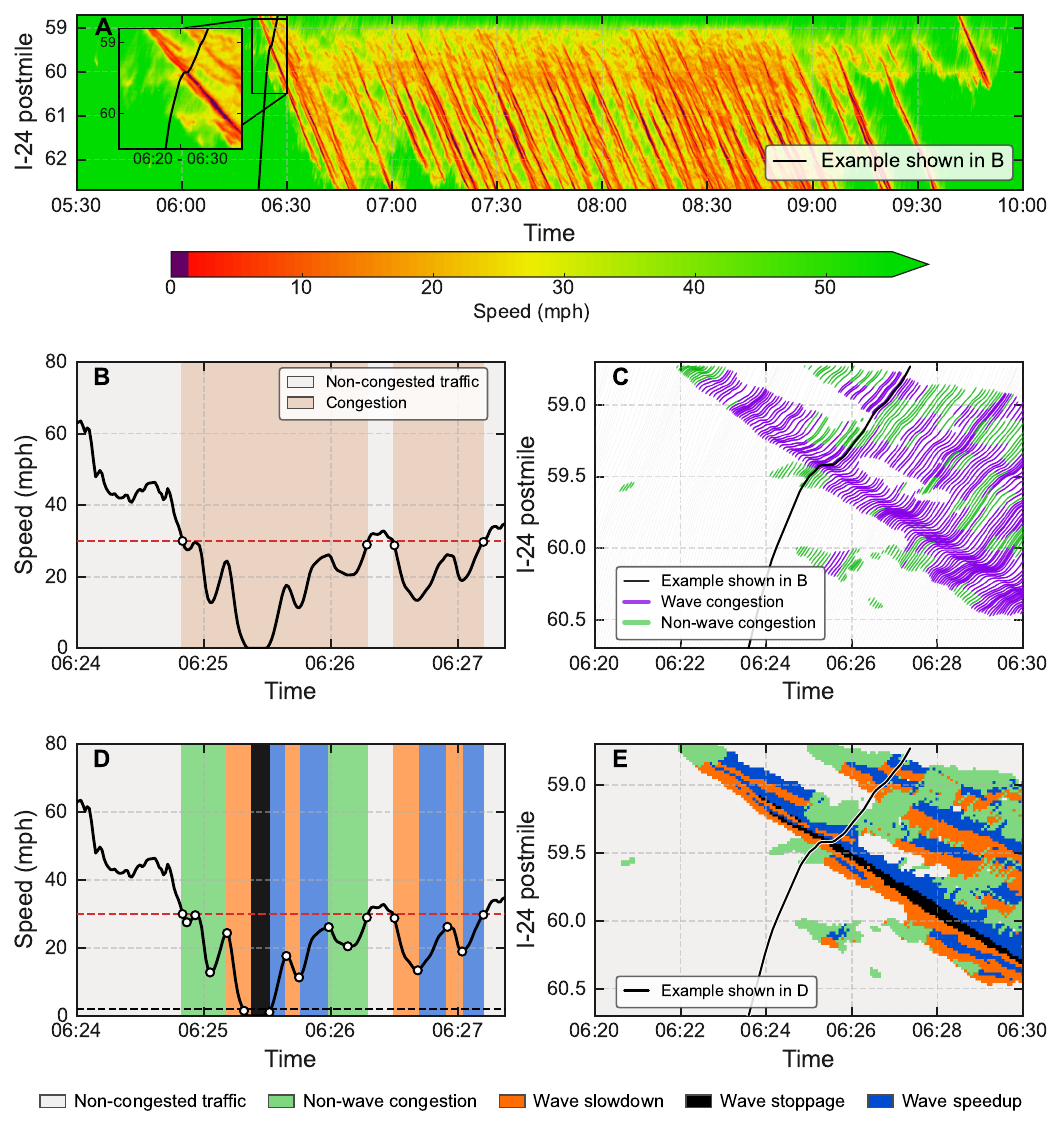}
    \caption{Terminologies used in this article: (\textbf{A}) Time--space diagram of the mean speed field color coded by speed; (\textbf{B} and \textbf{D}) Speed profile of a virtual trajectory representing the stop-and-go traffic and the state of the trajectory, including non-congested traffic (over 30 mph); (\textbf{C}) multiple virtual trajectories generated from the per-lane mean speed field, color coded by different states; (\textbf{E}) Traffic state of each location in time and space colored on time--space diagram. A detailed definition of each state can be found in Materials and Methods.
    }
    \label{fig:term}
\end{figure}

\subsection*{Crash Annotation and Validation}
To identify crashes, we manually inspect the complete daily time–space diagrams derived from I-24 MOTION vehicle trajectories. We flag unusual traffic patterns and review the corresponding camera footage to determine whether a crash or another event occurred. We also inspect video associated with events recorded by the Tennessee Department of Transportation Traffic Management Center, which provides an additional redundant source of candidate events. For each video-confirmed crash, we manually annotate each observed crash with a precise vehicle location and time of crash, as well as a brief categorical description of the crash \textit{mechanism} determined from viewing the selected video. Full details of the identification and annotation procedure are provided in the \textit{Supplementary Information}, Crash Annotation Methods.

\subsection*{Traffic Wave Analysis}
Vehicle trajectories extracted from the video~\cite{MOTION} are aggregated by lane into a high-resolution \textit{mean speed field}, which gives the average traffic speed at each roadway position and time (\figurename~\ref{fig:term}A; see \textit{Supplementary Information}, Mean Speed Field and Virtual Trajectories). We generate \textit{virtual trajectories} through this field, each representing the path of a vehicle moving at the local mean traffic speed (\figurename~\ref{fig:term}C). The speed profile along a virtual trajectory records the sequence of deceleration and acceleration that a vehicle would experience while traversing stop-and-go traffic (\figurename~\ref{fig:term}B).  We use these speed profiles to classify traffic at each point in time and space. Speeds above 30~mph are classified as \textit{non-congested traffic}. At lower speeds, traffic is classified as \textit{wave congestion} when the associated slowdown propagates through successive vehicles for more than 0.1~mile, and as \textit{non-wave congestion} otherwise. We further divide wave congestion into \textit{wave slowdown}, \textit{wave stoppage}, and \textit{wave speedup}, corresponding to the decelerating, stopped or nearly stopped, and accelerating portions of the speed profile (\figurename~\ref{fig:term}D). The resulting classifications are mapped across the time–space domain in \figurename~\ref{fig:term}E. Full definitions of all traffic states are provided in \textit{Supplementary Information}, Taxonomy of Traffic States, and step-by-step methods for wave analysis are provided in \textit{Supplementary Information}, Traffic State and Wave Analysis.

\section*{Acknowledgments}
We acknowledge the work involved in developing the Tennessee Department of Transportation (TDOT) I-24 MOTION testbed. This work was supported by the Tennessee Department of Transportation (Grant OTH2023-01F-01 and University Technical Assistance Program Grant 402526), the Tennessee Department of Economic and Community Development (Grant 33001-0000017029), the National Science Foundation (Grants 2434400 to D.B.W. and J.S., and 2111688 to J.S.), and Vanderbilt University (Lacy-Fischer Interdisciplinary Research Grant 18333-GS-LFG-S2025 and Dissertation Enhancement Grant 19199-DEG-F25 to J.J.).

\section*{Author Contributions}
Author contributions:J.J., D.G., G.Z., W.B., J.S., B.P., and D.B.W. designed and performed research; J.J., D.G., G.Z., and W.B. contributed new analytic tools and data; J.J. and D.G. analyzed data; and J.J., D.G., G.Z., W.B., J.S., B.P., and D.B.W. wrote the paper.

\FloatBarrier

\begingroup
\interlinepenalty=10000
\bibliography{safety}
\endgroup

\clearpage
\setcounter{figure}{0}
\setcounter{table}{0}
\setcounter{equation}{0}
\renewcommand{\thetable}{S\arabic{table}}
\renewcommand{\thefigure}{S\arabic{figure}}
\begin{center}
{\LARGE\bfseries Supplementary Information}
\end{center}
\bigskip

\SItext
\subsection*{Crash Annotation Methods}
\begin{figure}[htbp]
    \centering
    \includegraphics[height=0.70\textheight,keepaspectratio,width=0.90\linewidth]{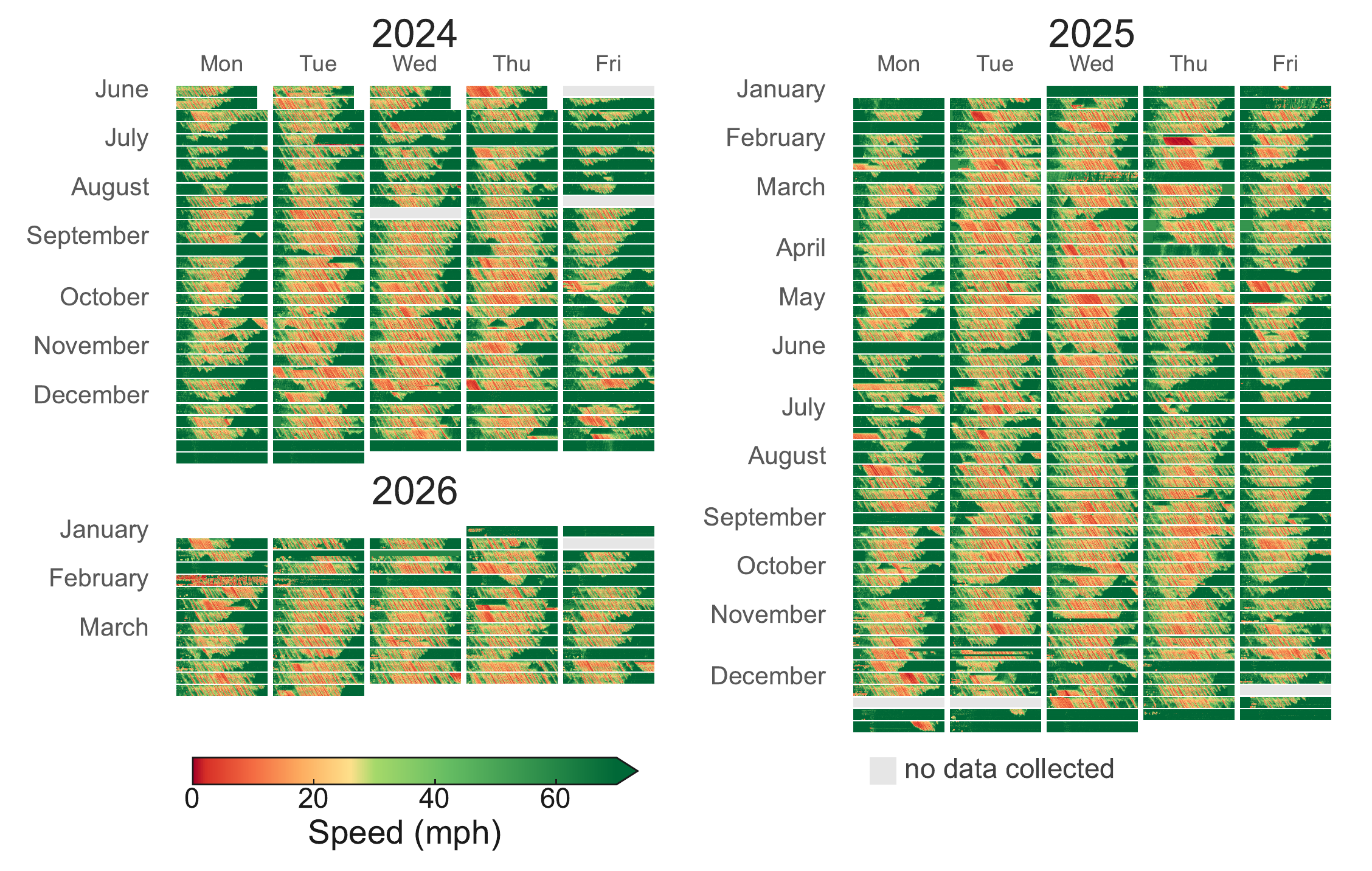}
    \caption{Time--space diagrams for all the days from June 2024 to March 2026 included in this study, arranged as a calendar. Columns are weekdays (Monday to Friday), rows are consecutive weeks, and trajectories are colored by the mean speed. Gray marks days without data collection.
    }
    \label{S-fig:calendar}
\end{figure}

Video data from I-24 MOTION is processed via computer vision algorithms~\cite{gloudemans2024so} into vehicle trajectory data and mean speed field data per time-space location and archived each day. \figurename~\ref{S-fig:calendar} shows a summary of the data produced by I-24 MOTION each day.

\begin{figure}[H]
    \centering
    \includegraphics[height=0.70\textheight,keepaspectratio,width=\linewidth]{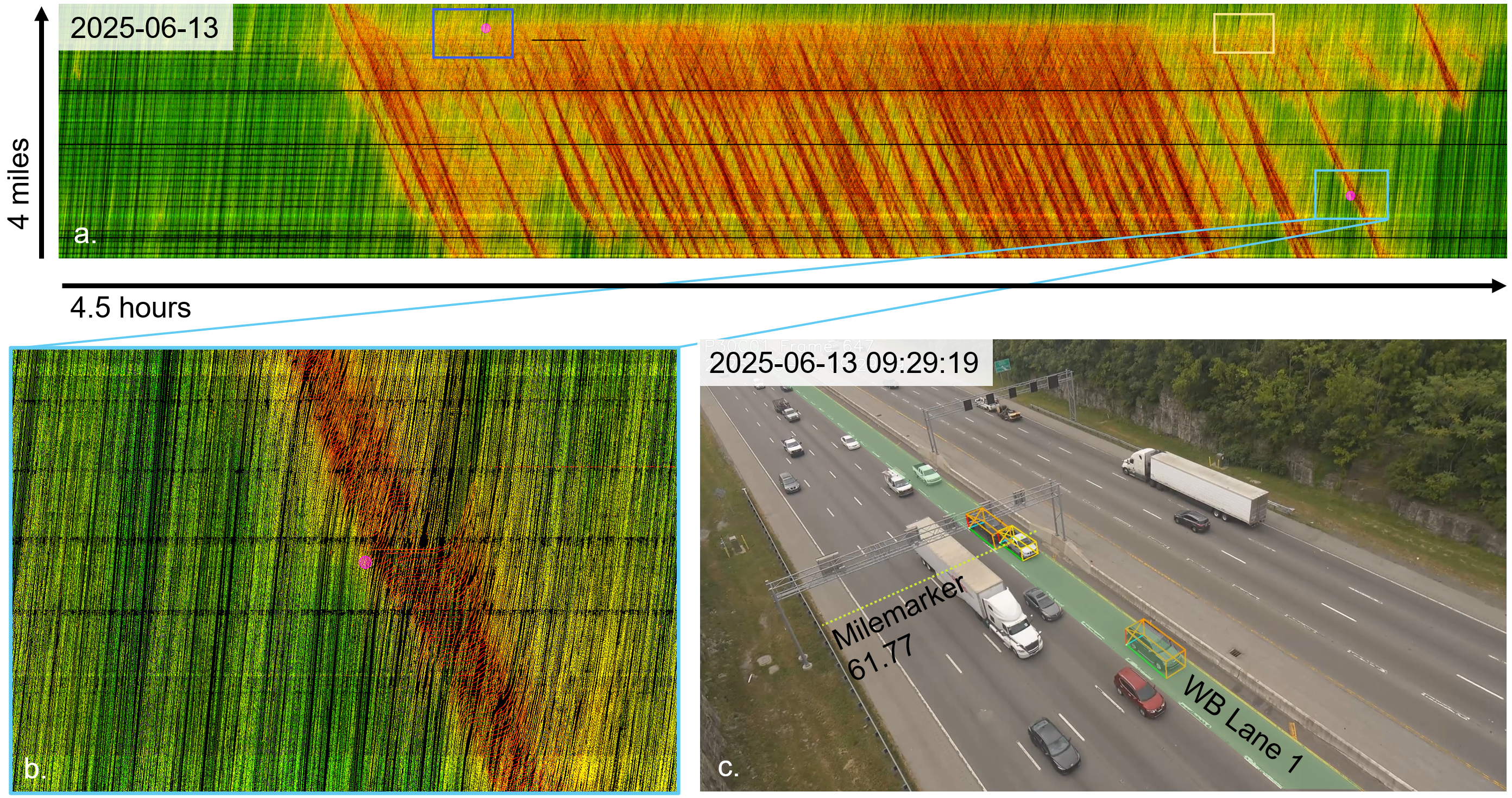}
    \caption{\textbf{a.)} Example time space diagram depicting 4.5 hours of vehicle trajectory data along the 4-mile I-24 MOTION stretch. Human identified areas of interest are shown with boxes. \textbf{b.)} A zoomed view of an area of interest shows vehicles briefly stopping after wave slowdown, and is used to further refine which camera and time to inspect in video. \textbf{c.)} Video frame depicting moment of crash, and the corresponding time, lane, and milemarker annotations. The crash mechanism is defined as rear end (Vehicle A slows down, vehicle B fails to stop in time and rear ends Vehicle A.)}
    \label{S-fig:annotation}
\end{figure}

Raw trajectory data is used to generate a time--space diagram for each day, with every vehicle trajectory shown. This time-space diagram is inspected by human annotators for any anomalous events (e.g., congestion, stopped vehicles, lane closures, slow moving vehicles, etc.) Additionally, events of interest selected via this method are joined with all known events from the Tennessee Department of Transportation's Traffic Management Center event database (the agency responsible for monitoring and responding to traffic incidents on the Interstate 24 roadway segment).  For each event of interest, the corresponding video data files captured by I-24 MOTION are inspected by a human annotator. The human annotator determines from the video whether a crash occurred, and if so records the precise time (1 second precision) and mile-marker (0.01 mile precision) at which the event occurred as well as a brief description of the crash mechanism. For rear end crashes, the crash position and lane of travel is recorded at the location of the rear-ending vehicle's front bumper and the other vehicle's rear bumper at the time of the collision. For lane change crashes, the location of the middle of the rear of the lane-changing vehicle is recorded, and the lane of the vehicle not changing lanes is recorded. For loss of control crashes, the location and lane of the rear of the vehicle at the point of first loss of control is recorded. \figurename~\ref{S-fig:annotation} shows an overview of the annotation process.

\tablename~\ref{S-tab:mechanism} provides a summary of all identified crash mechanisms for each crash. For ease of understanding, crash mechanisms are grouped into 5 major categories. \textit{Rear End} crashes include all rear-end events that occur in a single lane. \textit{Rear End and Lane Change} crashes include all crash mechanisms where a crash involves a rear end and occurs across multiple lanes. \textit{Lane Change} crashes involve the side of one vehicle making contact with another vehicle. \textit{Loss of Control} crashes involve a vehicle losing traction as the primary originating cause of any subsequent event. \textit{Other} includes a few other rare crash mechanisms.

\begin{table}[H]
\centering
\renewcommand{\arraystretch}{1.1}
\caption{Total identified count and grouping for each human-annotated crash mechanism.}
\begin{adjustbox}{max width=\linewidth}
\begin{tabular}{@{}lp{0.52\linewidth}p{0.30\linewidth}@{}}

\toprule
\textbf{Count} & \textbf{Crash Mechanism    }                                                                                                        & \textbf{Mechanism Grouping }    \\
\midrule
211   & Vehicle B slows/stops, Vehicle A fails to slow/stop and hits Vehicle B                                                     & Rear End               \\ \cmidrule{2-3}
18    & Vehicle A changes lanes directly into Vehicle B                                                                            & Lane Change            \\ \cmidrule{2-3}
15    & Vehicle A stops behind Vehicle B. Vehicle A accelerates too soon, rear ending Vehicle B                                    & Rear End               \\ \cmidrule{2-3}
12    & Vehicle B changes lanes cutting off Vehicle A. Vehicle A rear ends vehicle B                                               & Rear End + Lane Change \\ \cmidrule{2-3}
4     & Vehicle A loses control and hits guardrail/ runs off road                                                                  & Loss of Control        \\ \cmidrule{2-3}
4     & Vehicle B slows/stops, vehicle A swerves to avoid slowdown and hits Vehicle B or another vehicle                           & Loss of Control        \\ \cmidrule{2-3}
4     & Vehicle A follows Vehicle B in lane. Vehicle A attempts to change lanes and rear ends vehicle B                            & Rear End + Lane Change \\ \cmidrule{2-3}
4     & Vehicle A rolls backwards into Vehicle B while both are stopped                                                            & Other                  \\ \cmidrule{2-3}
2     & Vehicle B slows/stops. Vehicle A changes into same lane as Vehicle B and rear-ends Vehicle B                                & Rear End + Lane Change \\ \cmidrule{2-3}
1     & Vehicle A changes lanes to pass Vehicle B, loses control, and hits Vehicle A.                                              & Loss of Control        \\ \cmidrule{2-3}
1     & Vehicle A loses control due to non-traffic related conditions (e.g. weather) and hits vehicle B                            & Loss of Control        \\ \cmidrule{2-3}
1     & Hard braking causes Vehicle A to collapse as unsecured load slides                                                         & Other                  \\ \cmidrule{2-3}
1     & Vehicle B slows/stops, Vehicle A loses control braking behind Vehicle A and runs off road                                  & Loss of Control        \\
\midrule
278   & \textit{All}                                                                                                                      &                        \\
\bottomrule
\end{tabular}
\end{adjustbox}
\label{S-tab:mechanism}
\end{table}

\subsection*{Mean Speed Field and Virtual Trajectories}
We aggregate the raw vehicle trajectories processed from the I-24 MOTION system into lane-level mean speed fields using Edie's generalized definitions~\cite{edie1963discussion}. The time--space diagram is discretized into cells with a temporal resolution of $\Delta t=4$~s and a spatial resolution of $\Delta x=0.02$~mi. For cell $A_{ij}$, let $T_{ij}$ be the total time spent by all observed vehicles in the cell and let $D_{ij}$ be their total distance traveled within the cell. The mean speed is calculated as

\begin{equation}
\overline{v}_{ij}
=
\frac{D_{ij}}{T_{ij}}.
\label{S-eq:edie_mean_speed}
\end{equation}

The measured mean speed field is then smoothed and interpolated to obtain a continuous mean speed field $\widetilde{v}(x,t)$ via the adaptive smoothing method~\cite{treiber2003adaptive}.

For any query point $q=(x_q,t_q)$, we can generate a virtual vehicle trajectory that passes through that point based on the mean speed field. Let $X_q(t)$ denote the virtual vehicle's position at time $t$. Its trajectory is determined by the local mean-speed field according to

\begin{equation}
\frac{\mathrm{d}X_q(t)}{\mathrm{d}t}
=
{\widetilde{v}\!\left(X_q(t),t\right)},
\qquad
X_q(t_q)=x_q,
\label{S-eq:virtual_trajectory}
\end{equation}
where position is measured in miles, time in seconds, and speed in miles per hour. ~\Eqref{S-eq:virtual_trajectory} is solved both forward and backward in time using a fourth-order Runge--Kutta method with a $1$-s integration step. The speed field is interpolated between grid points using bicubic interpolation. The speed experienced by the virtual vehicle is

\begin{equation}
v_q(t)
=
\widetilde{v}\!\left(X_q(t),t\right).
\label{S-eq:virtual_speed}
\end{equation}

Thus, the virtual trajectory converts the Eulerian mean-speed field into a Lagrangian speed profile through the query point. Additional details on mean-speed-field processing and virtual-trajectory generation are available in our previous work~\cite{wavetoolkit}.

We base the analysis on the high-resolution mean speed field and the virtual trajectories derived from it for two reasons. First, this representation resolves the stop-and-go wave features that are the main focus of this study, at a spatial and temporal scale finer than the waves themselves. Second, complete vehicle-level trajectories are not currently available at the data quality and coverage required across the full study period~\cite{gloudemans2024so}. We would clarify that virtual trajectories describe the traffic states a vehicle would encounter, not the exact maneuvers of any individual driver; accordingly, we make no claim about microscopic-level correlates of crash occurrence. Virtual trajectories are generated at $1$~Hz throughout this study.

Mean density and volume fields are estimated from the same cell aggregation, as $\overline{k}_{ij}=T_{ij}/|A_{ij}|$ and $\overline{q}_{ij}=D_{ij}/|A_{ij}|$, where $|A_{ij}|=\Delta x\,\Delta t$ is the area of cell $A_{ij}$ in the time--space diagram. Summing $T_{ij}$ and $D_{ij}$ over the cells assigned to a given traffic state yields the total travel time (vehicle-hours) and total travel distance (vehicle-miles) accumulated in that state, which serve as alternative exposure measures for the crash rate estimates reported in \textit{Relative Crash Risk by Travel Distance and Travel Time}.

\subsection*{Traffic State and Wave Analysis}

We define a traffic wave as a recurring slowdown-and-speedup cycle for a platoon of vehicles, possibly involving a complete stoppage, that occurs below a critical speed $v_c$ and persists for at least a travel distance $\omega_d$. At each query point $q=(x_q,t_q)$ in the time--space diagram, where $x_q$ and $t_q$ denote the space and time of $q$, respectively, the method extracts two features: the kinematic state $k(q)$ and the wave travel distance $\omega(q)$. The remainder of this section describes the process of its estimation and  \tablename~\ref{S-tab:hyperparameters} summarizes the associated hyperparameters.

\subsubsection*{Kinematic state}
The kinematic state $k(q)$ represents the phase experienced by a vehicle at $q$. To determine it, we generate the full virtual trajectory $X_q(\cdot)$ through $q$~\Eqref{S-eq:virtual_trajectory} and construct a \emph{state function}
\[
\sigma_q:\;t\;\mapsto\;\sigma_q(t)\in\{\text{non-congested traffic},\text{slowdown},\text{stoppage},\text{speedup}\},
\]
where $\sigma_q(t)$ denotes the state assigned to the trajectory point $\left(X_q(t),t\right)$, i.e., the phase experienced at time $t$ by the virtual vehicle passing through $q$. The function is defined for every time $t$ in the horizon over which~\Eqref{S-eq:virtual_trajectory} is solved. Note that $X_q(t_q) = x_q$ and in this study we solve \Eqref{S-eq:virtual_trajectory} for the whole observation range of the mean speed field. The feature retained at the query point is the value of this function at the query time,
\[
k(q)=\sigma_q(t_q).
\]
\tablename~\ref{S-tab:kinematic_algorithm} summarizes the procedure described below.

\begin{table}[t!]
\caption{Kinematic-state identification at a query point $q=(x_q,t_q)$. Here $\sigma_q(t)$ denotes the state assigned to the point $\left(X_q(t),t\right)$ on the virtual trajectory through $q$, $[l_j,r_j]$ the $j$-th stoppage interval, and $\mathrm{prom}(m)$ the prominence of a local minimum $m$ of $v_q$; the step numbers in parentheses refer to the corresponding steps in the text.}
\label{S-tab:kinematic_algorithm}
\centering
\small
\begin{adjustbox}{max width=\linewidth}
\begin{tabular}{@{}rp{0.92\linewidth}@{}}
\toprule
\multicolumn{2}{@{}l}{\textbf{Input:} $\widetilde{v}(x,t)$;\quad $q=(x_q,t_q)$;\quad $v_c$, $v_s$, $v_p$, $T_b$} \\
\multicolumn{2}{@{}l}{\textbf{Output:} $k(q)\in\{\text{non-congested traffic},\text{slowdown},\text{stoppage},\text{speedup}\}$} \\
\midrule
1 & $X_q(\cdot)\leftarrow$ solution of~\Eqref{S-eq:virtual_trajectory};\quad $v_q(t)\leftarrow\widetilde{v}\!\left(X_q(t),t\right)$ \hfill (Step 1) \\
2 & $\sigma_q(t)\leftarrow\text{non-congested traffic}$ for all $t$ with $v_q(t)>v_c$ \hfill (Step 2) \\
3 & $\{C_k\}\leftarrow$ maximal intervals on which $v_q(t)\leq v_c$ \hfill (Step 2) \\
4 & \textbf{for} each congestion period $C_k$ \textbf{do} \\
5 & \quad $\{[l_j,r_j]\}\leftarrow$ maximal intervals in $C_k$ on which $v_q(t)\leq v_s$ (stoppages) \hfill (Step 3) \\
6 & \quad $\sigma_q(t)\leftarrow\text{stoppage}$ on each $[l_j+T_b,\,r_j]$ (delayed onset) \hfill (Step 3) \\
7 & \quad $\mathcal{M}\leftarrow\left\{\text{local minima } m \text{ of } v_q \text{ in } C_k \text{ outside stoppages} : \mathrm{prom}(m)\geq v_p\right\}$ \hfill (Step 4) \\
8 & \quad $\sigma_q(t)\leftarrow\text{slowdown or speedup}$ on the remaining intervals, anchored at the stoppages and retained minima \hfill (Step 5) \\
9 & \textbf{end for} \\
10 & \textbf{return} $k(q)\leftarrow\sigma_q(t_q)$ \\
\bottomrule
\end{tabular}
\end{adjustbox}
\end{table}

\emph{Step 1: Speed profile.}
We solve~\Eqref{S-eq:virtual_trajectory} to generate the full virtual trajectory $X_q(\cdot)$ through $q$. Its speed profile is $v_q(t)=\widetilde{v}\!\left(X_q(t),t\right)$ from ~\Eqref{S-eq:virtual_speed}.

\emph{Step 2: Congestion periods.}
We label times with $v_q(t)>v_c$ as non-congested traffic. The remaining times form \emph{congestion periods} $C_1,\dots,C_K$, defined as maximal intervals on which $v_q(t)\leq v_c$. We process each congestion period independently.

\emph{Step 3: Stoppages.}
Within each congestion period, we identify every maximal interval $[l_j,r_j]$ with $v_q(t)\leq v_s$ as a \emph{stoppage}. Because spatio-temporal averaging smooths the sharp deceleration before a stop, the mean speed field can reach near-zero values while individual vehicles are still decelerating. We therefore delay each stoppage onset from $l_j$ to $l_j+T_b$ and assign the buffer $[l_j,l_j+T_b)$ to the slowdown identified in Step 5.

\emph{Step 4: Speed minima.}
To capture cycles that do not include a stoppage, we detect local minima of $v_q$ using \texttt{scipy.signal.\allowbreak find\_peaks}. We retain minima with prominence of at least $v_p$ and discard smaller fluctuations. The stoppages and retained minima form the \emph{anchors} of the congestion period.

\emph{Step 5: Slowdowns and speedups.}
We label traffic approaching an anchor as a \emph{slowdown} and traffic leaving an anchor as a \emph{speedup}. Thus, each congestion period begins with a slowdown to its first anchor and ends with a speedup from its last anchor. Between consecutive anchors, the label changes from speedup to slowdown at the intervening speed maximum if that maximum exceeds both anchors by at least $v_p$. Otherwise, the entire interval receives one label: slowdown if its final speed is no greater than its initial speed, and speedup otherwise. If a congestion period has no anchor, we split it at its speed maximum into a speedup followed by a slowdown; either interval may be empty.

Steps 2--5 segment the time horizon into intervals and assign one state to each, which defines $\sigma_q(t)$ at every time $t$ along the full virtual trajectory. The feature assigned to the query point is the state at the query time,
\begin{equation}
k(q)=\sigma_q(t_q)\in\{\text{non-congested traffic},\text{slowdown},\text{stoppage},\text{speedup}\}.
\end{equation}

\begin{table}[t!]
\caption{Summary of symbols for hyperparameters used in the wave analysis method.}
\label{S-tab:hyperparameters}
\centering
\begin{adjustbox}{max width=\linewidth}
\begin{tabular}{ll}
\toprule
Symbol & Description \\ \midrule
$v_c$ & Critical speed separating non-congested traffic from congestion\\
$v_s$ & Stoppage threshold speed on the mean speed field\\
$v_p$ & Minimum prominence of local speed extrema\\
$T_b$ & Stoppage-onset buffer time\\
$\omega_d$ & Minimum wave travel distance \\
\bottomrule
\end{tabular}
\end{adjustbox}
\end{table}

\subsubsection*{Wave tracking method}
The wave travel distance $\omega(q)$ measures how far the wave encountered by the virtual vehicle released at $q$ has propagated. It is defined only for congested states; query points with $k(q)=\text{non-congested traffic}$ are not part of a wave and receive no wave travel distance. For event analysis, we write the query point as $q=(x_e,t_e)$.

\begin{figure}[H]
 \centering
 \includegraphics[height=0.70\textheight,keepaspectratio,width=0.8\linewidth]{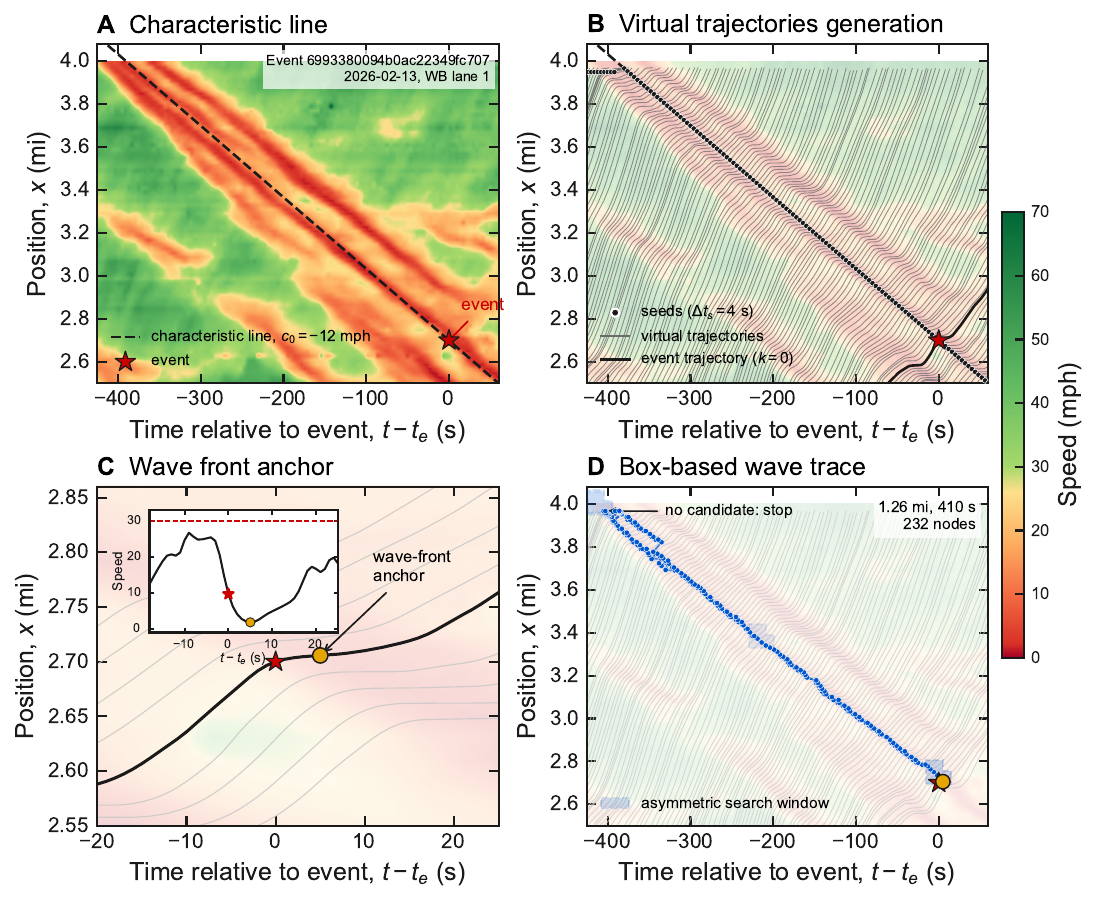}
 \caption{The four stages of the wave-tracking method applied to observed
 event
 (February 13, 2026).
 (A) The prescribed $-12$ mph characteristic passes through the event in the
 measured speed field. (B) Seeds spaced 4 s apart generate the virtual trajectories; the $k=0$ event trajectory is highlighted.
 (C) The event occurred during a slowdown at 9.7 mph, and the first subsequent
 local speed minimum, 5 s after the event, defines the wave-front anchor.
 (D) Wave track with the asymmetric search box. The traced wave covers 1.26 mi over
 410 s before no further candidate is found.}
 \label{S-fig:wave-tracking-real}
\end{figure}

We represented the lane-level traffic state by the smoothed Eulerian speed field $\widetilde v(x,t)$ defined above, where $x$ increases in the direction of westbound travel. For each event at $(t_e,x_e)$, we placed a prescribed backward characteristic of speed $c_0=-12$~mph through the event (\figurename~\ref{S-fig:wave-tracking-real}A). This line is used only to position probes; the subsequently estimated wave front is not constrained to have speed $c_0$. Probe $k$ was placed every $\Delta t_s=4$~s according to

\begin{equation}
 t_k=t_e+k\Delta t_s,
 \qquad
 x_k=x_e+\frac{c_0}{3600}(t_k-t_e),
 \label{S-eq:wave-tracking-seeds}
\end{equation}

where $k$ is an integer and $k=0$ denotes the event probe. Seeds outside the time--space domain were discarded. In the production analysis, after the characteristic left the observed domain, up to 30 additional probes remained spaced 4~s apart in time and were pinned 0.05~mi inside the downstream boundary.

We first used the $k=0$ trajectory, i.e., the virtual trajectory through $q=(x_e,t_e)$, to determine whether the event occurred in a wave and to select a wave-front anchor (\figurename~\ref{S-fig:wave-tracking-real}C). Applying the kinematic-state procedure above to this trajectory yields the event state $k(q)$ together with the stoppages and speed minima of its congestion periods. Events with $k(q)=\text{non-congested traffic}$ were classified as out of wave and were not traced. Otherwise, the anchor followed from the state: for a slowdown, the first local minimum of $v_q$ at or after $t_e$; for a speedup, the last local minimum at or before $t_e$; and for a stoppage, the entry point $l_j$ of the containing stoppage. Flat minima were represented by their first sample. Unlike the state decomposition, anchor selection and the graph search below imposed no prominence threshold on minima; the condition $v_q\leq v_c$ already excluded free-flow fluctuations.

Beginning at the anchor, we linked the same wave signature across consecutive virtual trajectories by constructing a directed graph with a breadth-first search (\figurename~\ref{S-fig:wave-tracking-real}D). Each node is a wave-front sample on one virtual trajectory, and each edge connects a node to the matched sample on the immediately preceding trajectory. Let node $i$ have coordinates $(t_i,x_i)$, and let $B_i$ be the greatest position reached along the path from the anchor to node $i$. A local minimum $(t,x)$ on the immediately preceding virtual trajectory was accepted when

\begin{equation}
 \begin{aligned}
  t_i-20 &\le t \le t_i+10,\\
  B_i-0.01 &\le x \le
  \begin{cases}
   x_i+0.10, & t\le t_i,\\
   x_i+0.05, & t>t_i,
  \end{cases}
 \end{aligned}
 \label{S-eq:wave-tracking-box}
\end{equation}

where time is in seconds and position is in miles. The stepped upper boundary provides more spatial reach on the backward-time side, whereas the pathwise lower bound tolerates sub-grid front jitter without allowing the tolerance to accumulate into drift. Every in-window minimum at or below $v_c$ became a node joined to node $i$ by an edge. If an in-window sample belonged to a stoppage, the edge instead connected to the stoppage-entry sample, even when that entry lay outside the window. Each newly added node then initiated the same search on the preceding trajectory. The search stopped when no unvisited candidate remained or no preceding trajectory was available; the resulting graph could therefore branch rather than form a single path.

For a nonempty graph, we defined the first appearance of the wave as the node $j_0$ with the earliest time. The reported propagation distance and duration were

\begin{equation}
 D=x_{j_0}-\min_j x_j,
 \qquad
 T=\max_j t_j-\min_j t_j.
 \label{S-eq:wave-tracking-properties}
\end{equation}

This definition makes $D$ a property of the traced wave rather than the distance between the event and the first detected node. We also retained the full spatial span, $\max_j x_j-\min_j x_j$, the number of nodes, and the maximum path length from the anchor. For the pointwise analysis, we set $\omega(q)=D$.

\begin{figure}[H]
    \centering
    \includegraphics[height=0.70\textheight,keepaspectratio,width=0.8\linewidth]{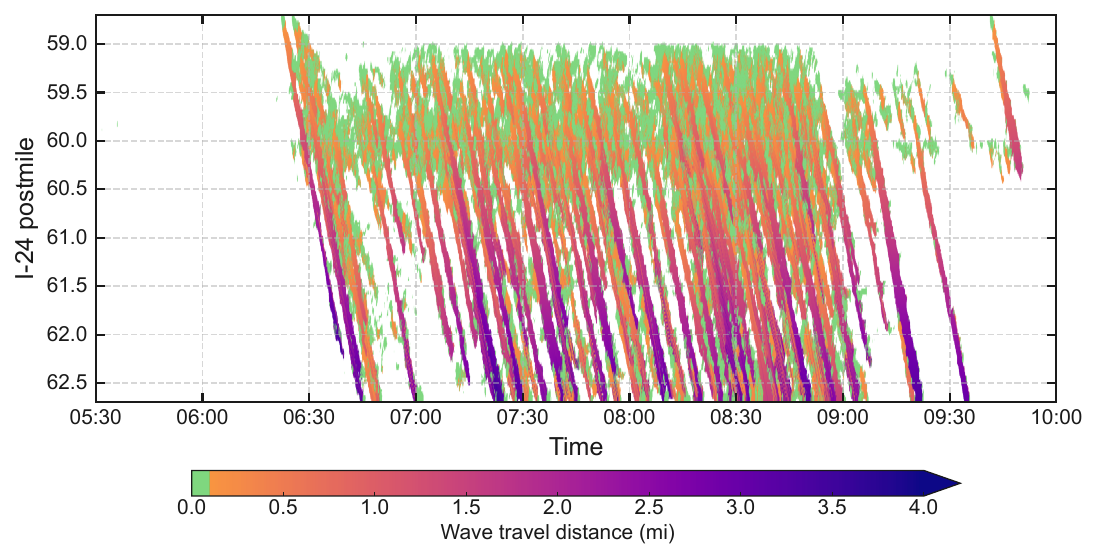}
    \caption{Wave travel distance over a morning-peak-hour period, computed at the same temporal and spatial resolution as the mean velocity field, and visualized using a color scale representing travel distance. Distances under $\omega_d = 0.1$ mile are coded in light green.}
    \label{S-fig:wave_distance_heatmap}
\end{figure}

This pointwise definition allows the same method to be used for event analysis and time--space diagram analysis. In event analysis, $q$ is the annotated event time and location. In time--space analysis, $q$ is the center of a time--space cell. \figurename~\ref{S-fig:wave_distance_heatmap} demonstrates the wave travel distance distribution for a morning of time--space diagram analysis. Points associated with a low-speed disturbance for which $\omega(q)<\omega_d$ are classified as non-wave congestion (as shown as light green in~Fig.~3 of the main text), rather than as part of a developed traffic wave. In this study, we use $v_c=30$~mph, $v_s=2$~mph, $v_p=1$~mph, $T_b=3$~s, and $\omega_d=0.1$~mi.

\subsection*{Taxonomy of Traffic States}
\begin{figure}[H]
    \centering
    \includegraphics[height=0.70\textheight,keepaspectratio,width=0.5\linewidth]{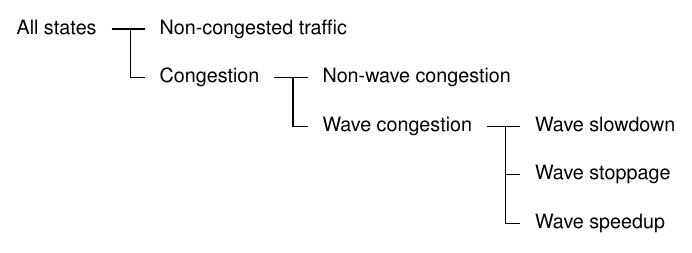}
    \caption{Hierarchical taxonomy of traffic states. Congested states are first separated according to whether the oscillations propagates as a wave (i.e. more than 0.1 mile in this study), and wave congestion is further classified by its kinematic signature.}
    \label{S-fig:state-taxonomy}
\end{figure}

As briefly discussed in the main text and illustrated in \figurename~\ref{S-fig:state-taxonomy}, we define a hierarchical taxonomy of traffic states. At the top level, traffic is classified into non-congested traffic and congested traffic (congestion) using the critical speed threshold $v_c$: observations with speed exceeding $v_c$ are categorized as non-congested traffic, whereas observations with speed at or below $v_c$ are categorized as congestion.

Within the congestion state, we further distinguish wave congestion from non-wave congestion based on the wave travel distance metric $\omega$ and a predefined threshold $\omega_d$. Specifically, congestion is classified as wave congestion when the measured wave distance exceeds the threshold $\omega_d$; otherwise, it is classified as non-wave congestion.
We note that the non-wave congestion typically correspond to the beginning of a wave or to a fixed bottleneck such as a ramp, both of which involve the same deceleration and re-acceleration that define a wave. We treat them as a separate category to isolate the collective character of propagating waves: a wave front propagates roughly 0.1 mile or more and is negotiated by more than ten drivers in succession, so that the crash risk it carries is a property of the traffic state rather than of any single vehicle.

Finally, wave congestion is subdivided into wave slowdown, wave stoppage, and wave speedup according to the kinematic state $k(q)$. Observations with $k(q)$ indicating slowdown are labeled as wave slowdown; those with $k(q)$ indicating stoppage are labeled as wave stoppage; and those with $k(q)$ indicating speedup are labeled as wave speedup.

\section*{Supplementary Notes}

\subsection*{Uniqueness and Necessity of the Data Collection}

I-24 MOTION is a densely instrumented open-road freeway observatory located along a 4-5 lane (per direction of traffic) stretch of Interstate 24 near Nashville, Tennessee. The system is comprised of 276 cameras mounted on 40 high-mast traffic poles along the roadway, providing complete and redundant coverage of the roadway over a distance of 4.2 mi (6.8 km). Video data from the system is processed using computer vision algorithms to extract precise vehicle trajectories for every vehicle that passes along the roadway. The testbed provides longitudinal day-to-day trajectory data at a scale not before realized with short term data collection efforts, nor available through existing crowd-sourced data from onboard GPS sensors due to data sparsity (not every vehicle on the roadway is represented in these datasets).

\subsection*{Reasons for the Inconsistent Conclusions in Previous Studies}
Reason for the longstanding debate in the congestion--safety relationship have concluded that congestion reduces crashes~\cite{shefer1997congestion}, has no effect~\cite{wang2009impact}, or increases them~\cite{chang2003relationship,golob2004freeway,zheng2010impact,yeo2013impact}, leaving the relationship unresolved. Crash is an event that happen at the time scale of second and space scale of meters. However, data used in the literature, such as loop detector data, is often aggregated at the time scale of minutes and space scale of hundreds of meters. This aggregation can lead to a mismatch about the traffic state at the time and location of the crash, which can affect the conclusions drawn about the relationship between congestion and crashes.

\subsection*{Characteristics of the Selected Study Section and Period}
97\% of heavy congestion on this stretch of roadway is contained within the weekday rush hour observation period, and this recording period also corresponds to heightened crash risk (41.8\% of total observed crashes during just 13.4\% of the total time, (see \textit{Additional Discussion on Interstate 24 Congestion, Flow and Congestion related crashes}). Over a representative two-week period of study in \cite{wavetoolkit}, an average of 80 traffic waves per lane per day were observed, with an average per-wave travel distance of around 1 mile.

\subsection*{Mechanism for Crashes in Non-Congested Traffic and Non-Wave Congestion}
In non-congested traffic, lane change maneuvers also account for many multi-vehicle crashes (10 out of 21), with 7 out of 21 other crashes resulting from loss of control (especially of a single vehicle in adverse weather conditions). In non-wave congestion, rear ends are likewise the primary crash mechanism (19 out of 29 crashes), as rapid deceleration patterns within a lane are just beginning to propagate (by definition, these patterns have not traveled far enough to be considered a traffic wave).

\subsection*{Relative Crash Risk by Travel Distance and Travel Time}

\begin{table}[H]
\centering
\caption{By travel time (weighted by density, i.e. vehicle hours)}
\begin{adjustbox}{max width=\linewidth}
\begin{tabular}{@{}lrr|rr|rr|ccccc}
    \toprule
    & \multicolumn{2}{c}{Crashes} & \multicolumn{2}{c}{\shortstack{Exposure}} & \multicolumn{2}{c}{Crash Rate} &  \multicolumn{5}{c}{Crash Mechanism} \\
    \cmidrule(lr){2-3} \cmidrule(lr){4-5} \cmidrule(lr){6-7} \cmidrule(lr){8-12}
    \rotatebox{0}{Congestion Regime} & \rotatebox{90}{Count} & \rotatebox{90}{Proportion (\%)} & \rotatebox{90}{Vehicle-Hours} & \rotatebox{90}{Proportion (\%)} & \rotatebox{90}{\parbox{4cm}{Per 10K Vehicle-Hours}} & \rotatebox{90}{Relative Rate} & \rotatebox{90}{Rear-End} & \rotatebox{90}{Lane Change} & \rotatebox{90}{Rear-End + Lane Change} & \rotatebox{90}{Loss of Control} & \rotatebox{90}{Other} \\
    \bottomrule
    \bottomrule
    Wave Congestion & 228 & 82.0 & 285166 & 36.31 & 8.00 & 14.7 & 203 & 4 & 14 & 3 & 4 \\ \midrule
    \hspace{3mm} a.) Wave Slowdown & 187 & 67.3 & 133493 & 17.00 & 14.0 & 25.8 & 173 & 3 & 8 & 3 & 0 \\
    \hspace{3mm} b.) Wave Stoppage & 32 & 11.5 & 31171 & 3.97 & 10.3 & 18.9 & 27 & 0 & 1 & 0 & 4 \\
    \hspace{3mm} c.) Wave Speedup & 9 & 3.2 & 120502 & 15.34 & 0.75 & 1.37 & 3 & 1 & 5 & 0 & 0 \\ \midrule
    Non-Wave Congestion & 29 & 10.4 & 113719 & 14.48 & 2.55 & 4.69 & 19 & 6 & 2 & 1 & 1 \\ \midrule
    Non-Congested Traffic & 21 & 7.6 & 386461 & 49.21 & 0.54 & 1.00 & 4 & 8 & 2 & 7 & 0 \\
    \bottomrule
    \bottomrule
    Total & 278 & 100.0 & 785346 & 100.00 & 3.54 & -- & 226 & 18 & 18 & 11 & 5 \\
    \bottomrule
  \end{tabular}
\end{adjustbox}
\end{table}

\begin{table}[H]
\centering
\caption{By travel distance (weighted by flow, i.e. vehicle miles)}
\begin{adjustbox}{max width=\linewidth}
\begin{tabular}{@{}lrr|rr|rr|ccccc}
    \toprule
    & \multicolumn{2}{c}{Crashes} & \multicolumn{2}{c}{\shortstack{Exposure}} & \multicolumn{2}{c}{Crash Rate} &  \multicolumn{5}{c}{Crash Mechanism} \\
    \cmidrule(lr){2-3} \cmidrule(lr){4-5} \cmidrule(lr){6-7} \cmidrule(lr){8-12}
    \rotatebox{0}{Congestion Regime} & \rotatebox{90}{Count} & \rotatebox{90}{Proportion (\%)} & \rotatebox{90}{Vehicle-Miles} & \rotatebox{90}{Proportion (\%)} & \rotatebox{90}{\parbox{4cm}{Per Million Miles}} & \rotatebox{90}{Relative Rate} & \rotatebox{90}{Rear-End} & \rotatebox{90}{Lane Change} & \rotatebox{90}{Rear-End + Lane Change} & \rotatebox{90}{Loss of Control} & \rotatebox{90}{Other} \\
    \bottomrule
    \bottomrule
    Wave Congestion & 228 & 82.0 & 5274959 & 24.48 & 43.2 & 28.7 & 203 & 4 & 14 & 3 & 4 \\ \midrule
    \hspace{3mm} a.) Wave Slowdown & 187 & 67.3 & 2491990 & 11.57 & 75.0 & 49.7 & 173 & 3 & 8 & 3 & 0 \\
    \hspace{3mm} b.) Wave Stoppage & 32 & 11.5 & 532422 & 2.47 & 60.1 & 39.8 & 27 & 0 & 1 & 0 & 4 \\
    \hspace{3mm} c.) Wave Speedup & 9 & 3.2 & 2250547 & 10.44 & 4.00 & 2.65 & 3 & 1 & 5 & 0 & 0 \\ \midrule
    Non-Wave Congestion & 29 & 10.4 & 2349625 & 10.90 & 12.3 & 8.18 & 19 & 6 & 2 & 1 & 1 \\ \midrule
    non-congested traffic & 21 & 7.6 & 13922248 & 64.61 & 1.51 & 1.00 & 4 & 8 & 2 & 7 & 0 \\
    \bottomrule
    \bottomrule
    Total & 278 & 100.0 & 21546831 & 100.00 & 12.9 & -- & 226 & 18 & 18 & 11 & 5 \\
    \bottomrule
  \end{tabular}
\end{adjustbox}
\end{table}

\subsection*{Additional Discussion on Interstate 24 Congestion, Flow and Congestion related crashes}

Data from other data sources covering a larger, 20 mile section of Interstate 24 (including the study segment) is leveraged to explore and assess alternative hypotheses. These data comparisons establish:
\begin{enumerate}
    \item The time period included in this study includes a large proportion of the overall crashes for this roadway segment (an estimated 43.5\% of all crashes in this segment).
    \item The study period captures almost all of the recurrent congestion on the studied roadway, which is associated with weekday morning rush hour traffic.
    \item Congestion is a typical factor in the larger set of crashes observable on Interstate 24, present before 74.4\% of all crashes but present just 24.3\% of the time in total.
\end{enumerate}

\subsubsection*{Auxiliary Data Sources}
Two auxiliary data sources are used to compare against crash and vehicle speed data on I-24 MOTION. The I-24 Smart Corridor is an instrumented segment of interstate roadway along Interstate 24 near Nashville, Tennessee, covering milemarkers 53 to 81 \cite{marvelPaper}. This system overlaps with the studied milemarker segment (58.7 to 62.7). This segment is instrumented with roadside \textit{radar detection systems} (RDS) at roughly 0.3 mile intervals. These sensors estimate vehicle flow (number of vehicles passing the sensor) and on-road vehicle speeds, aggregated across all lanes and across 30-second intervals. Data from the study period of June 1, 2024 to March 31, 2026 was used to analyze speed and vehicle counts within the corridor.

The Tennessee Department of Transportation's Region III Traffic Management Center is responsible for monitoring state-owned roadways, detecting and responding to traffic incidents such as crashes, debris on roadway, and disabled vehicles in a timely manner \cite{coursey2024ft}. Each incident detected by the DOT is assigned a unique ID on the public TDOT Smartways data feed. This data feed was archived over the course of this study from June 1, 2024 to March 31, 2026, during which time TDOT detected and responded to over 1386 crashes on Interstate 24 within the extents of the I-24 Smart Corridor, 185 of which were crashes within the spatial extents of the study.

\subsubsection*{Crash counts on the I-24 Smart Corridor}

\begin{figure}[H]
    \centering
    \includegraphics[height=0.70\textheight,keepaspectratio,width=\linewidth]{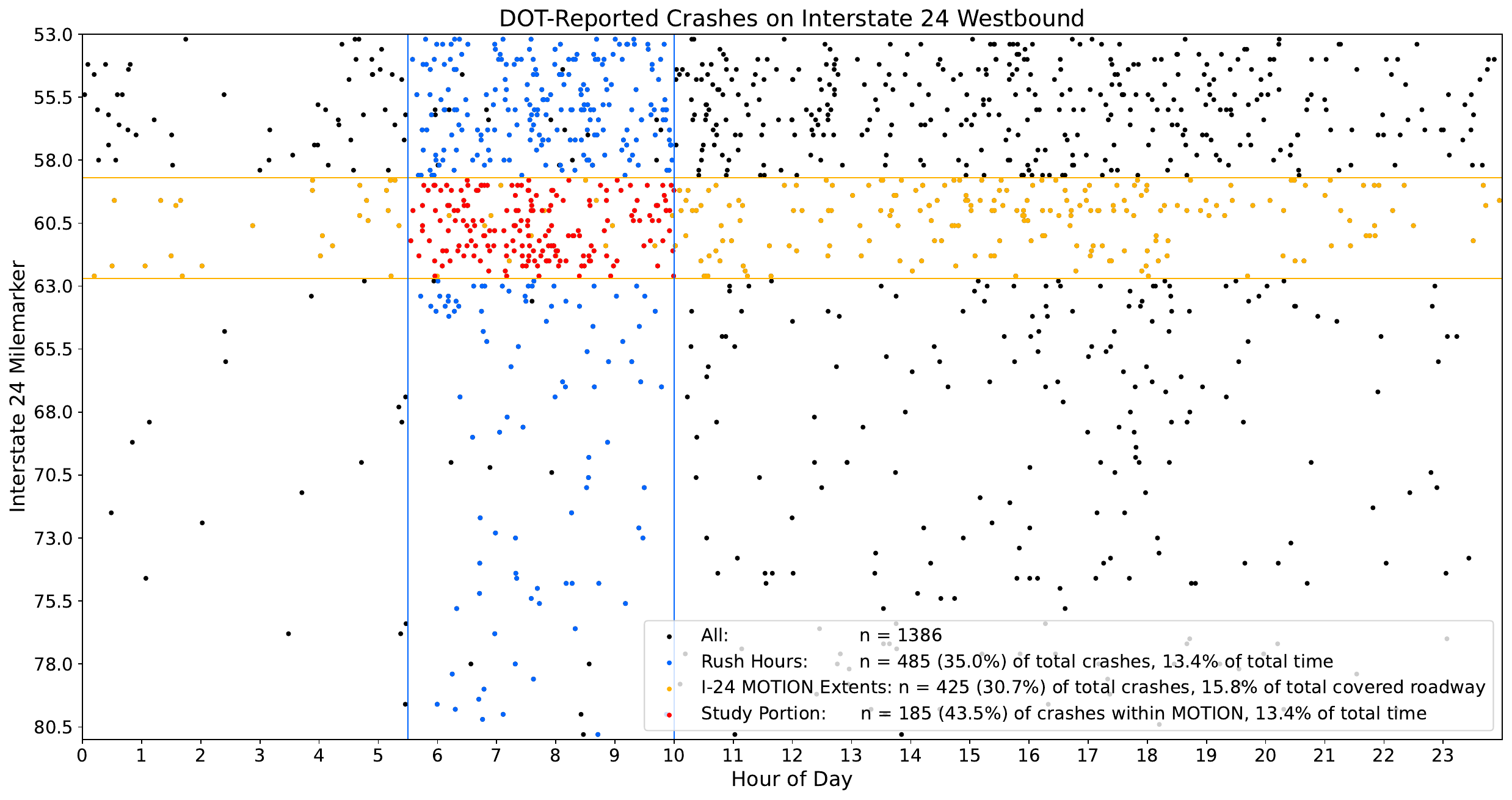}
    \caption{TDOT Smartways crashes by time of day and spatial location within the I-24 Smart Corridor. Crashes that occur during weekday morning rush hours are blue. Crashes that occur within the I-24 MOTION spatial extents are yellow. Crashes that occur within both are red.}
    \label{S-fig:i24-crash}
\end{figure}

\figurename~\ref{S-fig:i24-crash} shows the time of day and location for all crashes reported in the TDOT Smartways data feed. WB traffic travels in the direction of decreasing milemarker. Of the 1386 total crashes reported, 485 (35\% of total) crashes occurred during the peak congested weekday hours of 5:30 AM to 10:00 AM. Of the 425 crashes reported within the spatial extents of I-24 MOTION and this study, 185 crashes (43.5\%) occur within the study portion, which comprises just 13.4\% of the overall time (22.5 hours/week) covered in the Smart Corridor Data (168 hours/week). Thus, a disproportionately large number of the total crashes within the study spatial extents are included within the relatively small temporal extents of the study.

\subsubsection*{Vehicle speeds and congestion on the I-24 Smart Corridor}

\begin{figure}[H]
    \centering
    \includegraphics[height=0.70\textheight,keepaspectratio,width=\linewidth]{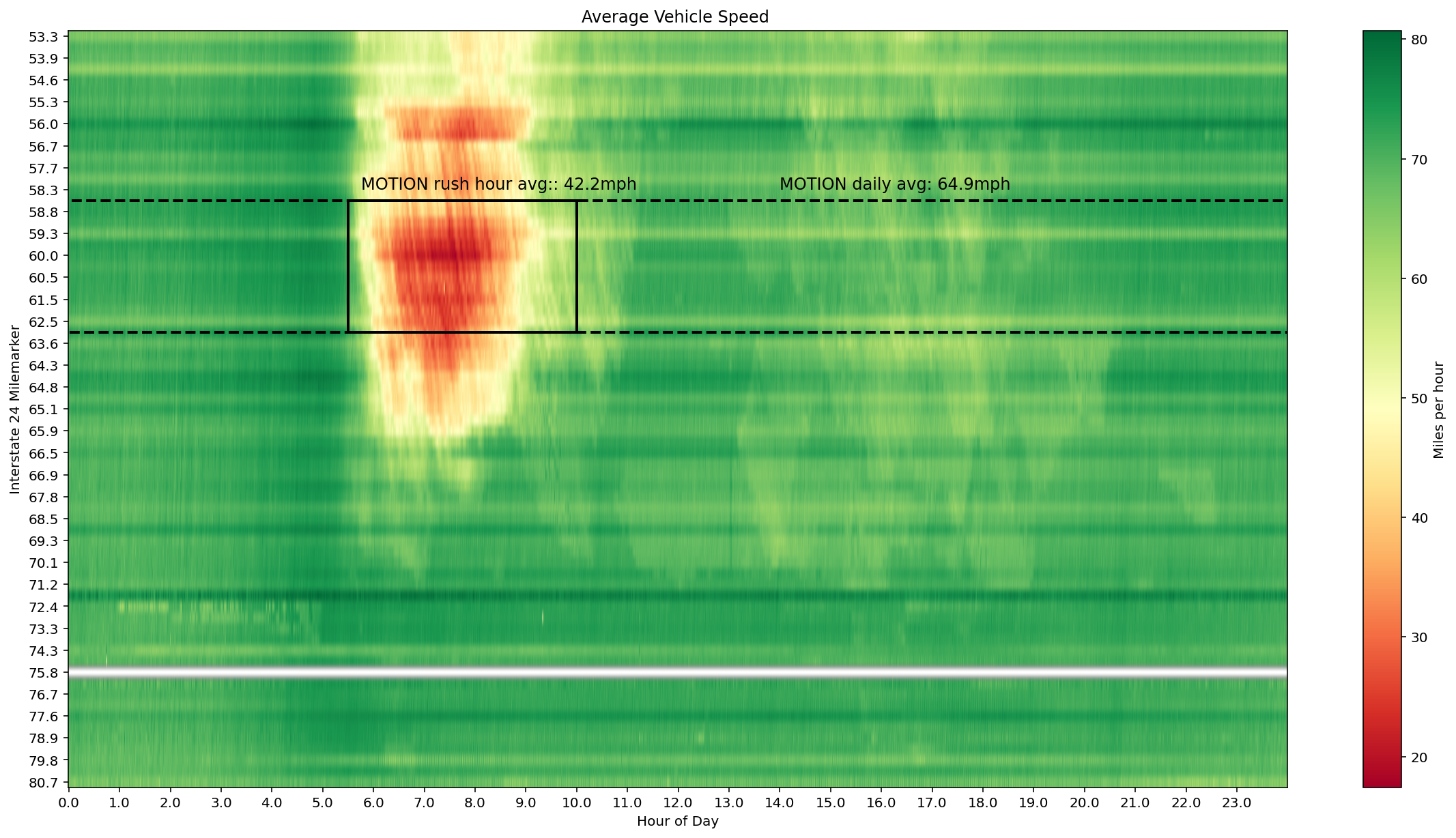}
    \caption{Speeds across the I-24 Smart Corridor, averaged across 30 second intervals. Horizontal band at milemarker 75.8 indicates a sensor outage.}
    \label{S-fig:i24-speed}
\end{figure}

\figurename~\ref{S-fig:i24-speed} shows the average speed across the I-24 Smart Corridor at each location and time of day, averaged across the study period from June 1, 2024 to March 31, 2026. Within the weekday morning rush hour period included in this study, the average speed of traffic is 42.2 miles per hour. By comparison, the average speed in this roadway for all other hours is 64.9 miles per hour. Nearly all traffic below 30 miles per hour is contained within the morning rush hours.

\begin{figure}[H]
    \centering
    \includegraphics[height=0.70\textheight,keepaspectratio,width=\linewidth]{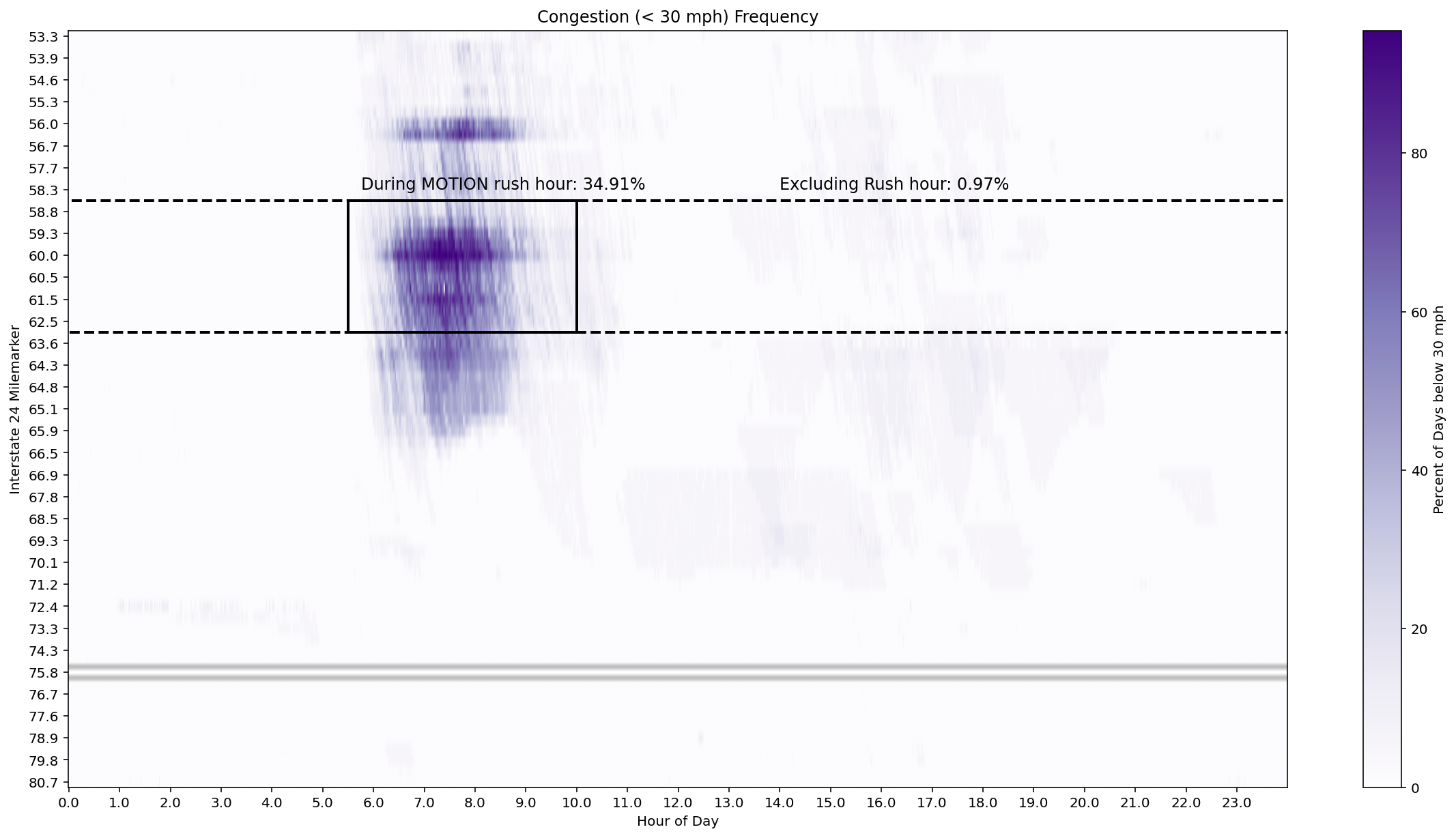}
    \caption{Proportion of congested (under 30 miles per hour) weekdays across the I-24 Smart Corridor, averaged across 30 second intervals. Horizontal band at milemarker 75.8 indicates a sensor outage.}
    \label{S-fig:i24-congestion}
\end{figure}

\figurename~\ref{S-fig:i24-congestion} shows the proportion of days for which speed was below 30 miles per hour (heavy congestion) at each location and time of day, across weekdays in the study period from June 1, 2024 to March 31, 2026. During the study period, the I-24 MOTION roadway segment is heavily congested 34.91\% of the time. By comparison, this roadway segment is congested during other hours just 0.97\% of the time. Thus, 97.3\% of congestion in the I-24 MOTION roadway segment is recurring morning rush hour congestion. The remaining congestion events may be due to occasional ramp queue backups, construction, disabled vehicles, weather, or other anomalous vehicle behaviors.

\subsubsection*{Presence of Congestion before Crashes on the I-24 Smart Corridor}

\begin{figure}[H]
    \centering
    \includegraphics[height=0.70\textheight,keepaspectratio,width=\linewidth]{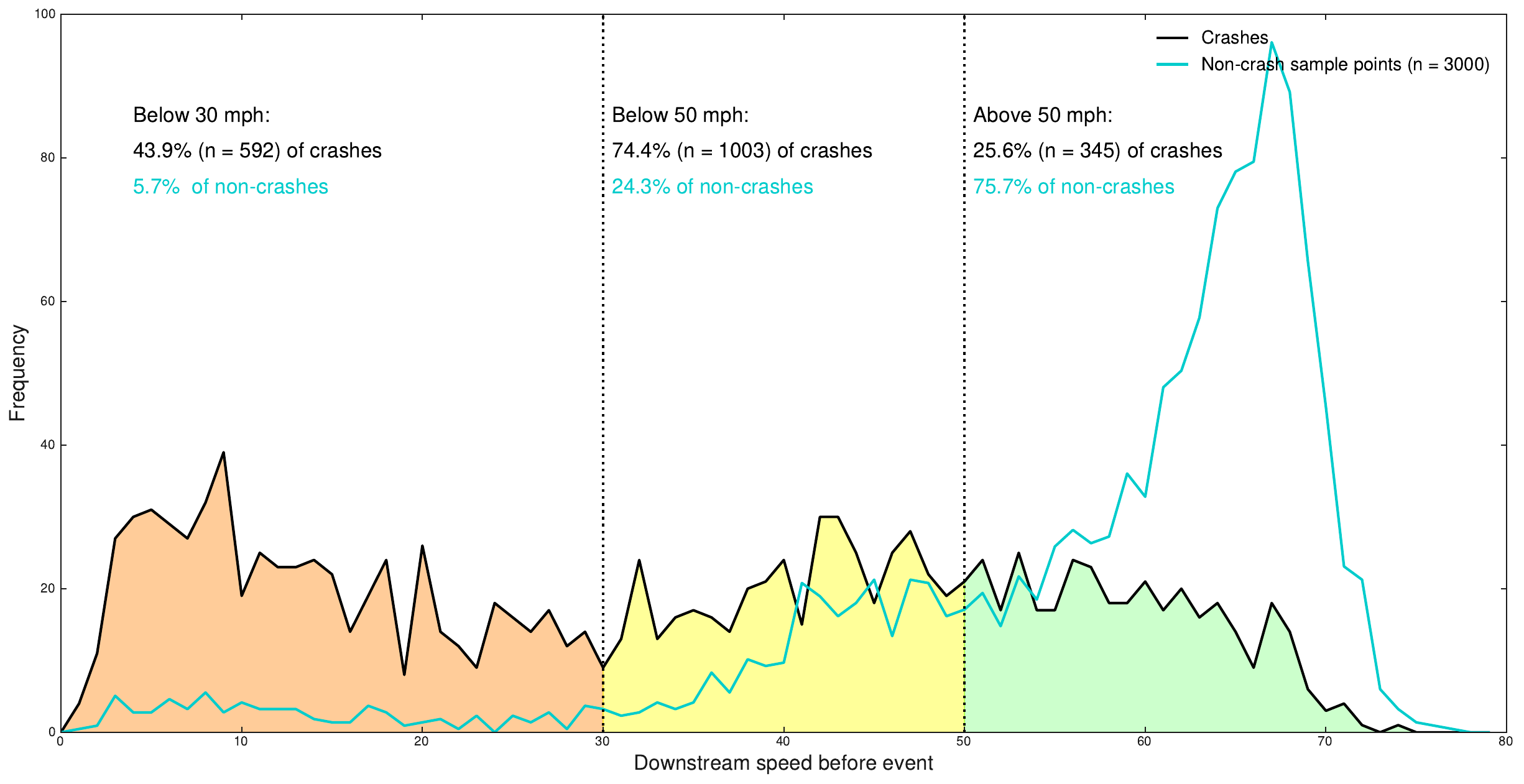}
    \caption{Histogram of preceding downstream speeds before a crash. Blue curve shows histogram of preceding downstream speeds for a set of randomly sampled time-space points (i.e. the average speed distribution).}
    \label{S-fig:congestion-hist}
\end{figure}

As shown previously, 97.3\% of congestion is recurring weekday morning congestion within the I-24 MOTION segment, yet only 43.5\% of TDOT Smartways reported crashes occur during this time period. To what extent is non-recurring congestion present preceding the remaining 56.5\% of crashes within the study spatial extents? To answer this, RDS speed data is leveraged to determine whether downstream congestion was present immediately preceding the crash. For each TDOT Smartways crash event, a search window of 15 minutes before the reported crash time and 2/3 mile downstream of the crash location is used. The minimum traffic speed within this search window is used to quantify the preceding congestion condition. For base rate (non-crash) comparison, the same search window size is used to find the downstream preceding speed for 3000 randomly sampled time and space points from within the same date range. \figurename~\ref{S-fig:congestion-hist} shows the pre-crash speed histogram resulting.  43.9\%  of crashes have a downstream preceding speed below 30 miles per hour, and 74\% have a downstream preceding speed below 50 miles per hour. Only 25.6\% of crashes occur with prevailing traffic conditions above 50 mph. By comparison, 75.6\% of randomly sampled points have preceding downstream traffic speeds above 50 mph, while just 24.4\% and 5.4\% of points show preceding traffic conditions below 50 mph and 30 mph, respectively. This data suggests that crashes occur disproportionately in areas where downstream congestion is present (74.4\% of crashes occur in regions with downstream traffic below 50 mph, while these regions account for just 24.3\% of total time.)

\subsection*{Robustness Checks}
Increased volume during rush hours alone is not enough to explain the high crash rate at wave slowdown fronts. Considering the 4-mile roadway segment included in this study, the study period accounts for 13.4\% of total time on the roadway segment, and 25.5\% of daily vehicle volume, but includes 41.8\% of the overall DOT-reported crashes in the roadway segment. Moreover, high vehicle volume cannot explain the difference in relative crash rates between wave slowdown and speedup regions.

\subsection*{Generalizability of the Findings}
Traffic waves are a globally observed collective phenomena, and have been shown from many countries (both developing and developed countries) by many different data sources, including connected vehicles~\cite{rempe2017phase,desai2022national,querfurth2025crash}, drones~\cite{chaudhari2025mitra,lee2025drift,han2026swarm} and roadside sensor networks~\cite{seo2020evaluation,treiber2000congested,wilson2011inductance,staes2021examining}, often extending for 20 miles and over an hour. While in the research community there are still debates around three-phase or two-phase traffic~\cite{schonhof2007empirical,kerner2009introduction,treiber2010three}, there is common agreement that the majority of congestion is comprised of traffic waves, with empirical evidence from data~\cite{treiber2010three,wilson2011inductance}.

Given the prevalence of traffic waves in congestion, but the lack of sensing technologies to detect traffic waves in most places, it is natural to question how frequently crashes occur within congestion on urban roadways. This question remains in general challenging to comprehensively address due to the difficulty in sensing the conditions preceding a crash and reporting crash location and time with enough spatial and temporal resolution to detect. Notable empirical works using low-resolution (e.g. inductive loop) sensor data is conflicted, variously concluding that congestion reduces crashes~\cite{shefer1997congestion}, has no significant effect~\cite{wang2009impact}, or slightly increases them~\cite{chang2003relationship}.  More recent datasets do capture vehicle trajectories prior to a crash~\cite{chen2024evaluating}, yet their limited coverage records only a handful (tens) of vehicles, offering only a partial view into the nature of pre-crash conditions. As more data become available due to the increasing prevalence of higher-fidelity sensing technologies, we can expect more clarity on this issue in coming years.

In this study, 92.4\% of crashes within the study period occurred in congestion and 82.0\% of these crashes are in wave congestion; but how does congestion relate to crashes outside of peak hours? We contextualize this finding within all DOT-reported crashes during the same study period of June 1, 2024 to March 31, 2026 are assessed (n = 1386), over a larger 20 mile stretch of roadway with less recurrent congestion for all hours of each week (see \textit{Additional Discussion on Interstate 24 Congestion, Flow and Congestion related crashes} for more details).  Downstream traffic speeds preceding the crash are used as an indicator for the presence of congestion. Of these crashes, 43.9\% are found to have downstream congestion below 30 miles per hour, and 74\% show downstream congestion below 50 miles per hour. Only 25.6\% of crashes occur with preceding traffic conditions above 50 mph. By comparison, for a set of randomly sampled time-space points over the same time, 75.6\% of points have preceding traffic conditions above 50 mph, 24.4\% and 5.4\% of points show preceding traffic conditions below 50 mph and 30 mph, respectively. Thus, at least on this roadway, there is strong evidence that a majority of crashes (74\%) on this urban roadway are congestion related even outside of normal hours for recurrent congestion. Moreover, this is not simply a reflection of normal traffic speed distribution (in which 75.6\% of data shows no downstream congestion).

At present, while traffic waves are observable through a number of transportation sensing deployments worldwide, likely a large proportion of roadways on which they are present are not equipped with sufficient sensing to detect them. I-24 MOTION remains as of publication time one of the few long-term testbeds capable of measuring the effects of waves on individual drivers and precise crash occurrence times and locations necessary to reach the findings in this paper (leveraging 100 foot and 4 second speed resolution across a large spatial range) Thus, it is too soon to conclude that waves are involved in a majority of urban crashes everywhere, as emergent traffic conditions are at least somewhat affect by local differences in driving customs and behaviors, as well as local roadway geometries; However, we would argue that traffic wave exposure at a crash site merits special attention in crash reporting and investigation in the future as more data becomes available to support such a field. Given the high proportion of crashes occurring within traffic waves in our study data, and the increasingly supported prevalence of traffic waves on thousands of roadways around the world, leaving the scenario unaddressed would represent a substantial missed opportunity for freeway road safety.

\end{document}